\documentclass[aps,prl,reprint,superscriptaddress,nobibnotes,nofootinbib,longbibliography,floatfix]{revtex4-2}
\usepackage[T1]{fontenc}

\usepackage{amsmath,amssymb,mathtools,amsthm}
\usepackage{microtype}
\usepackage{pifont}
\usepackage{tikz}
\usepackage{pgfplots}
\pgfplotsset{compat=1.18}

\newcommand{\mc}{\mathcal}
\newcommand{\mb}{\mathbb}
\newcommand{\C}{\mathbb C}
\newcommand{\R}{\mathbb R}
\newcommand{\E}{\mathbb E}
\DeclareMathOperator{\Tr}{Tr}
\DeclareMathOperator{\rank}{rank}
\DeclareMathOperator{\ran}{ran}
\newcommand{\Smin}{S_{\min}}
\newcommand{\Db}{D_{\rm b}}
\newcommand{\bU}{\boldsymbol U}
\newcommand{\rf}{\mathfrak R}
\newcommand{\ket}[1]{\lvert #1\rangle}
\newcommand{\bra}[1]{\langle #1\rvert}

\usetikzlibrary{decorations.pathreplacing,arrows.meta,calc}
\definecolor{qink}{HTML}{1F2937}
\definecolor{qframe}{HTML}{B4BCC8}
\definecolor{qmuted}{HTML}{5B6472}
\definecolor{qorange}{HTML}{BF7309}
\definecolor{qorangefill}{HTML}{F7DFB5}
\definecolor{qteal}{HTML}{178F80}
\definecolor{qtealfill}{HTML}{C9E9E3}
\tikzset{
  gate/.style={draw,fill=white,inner sep=2pt,minimum height=6mm,minimum width=6mm,font=\small},
  ctrl/.style={circle,fill,inner sep=0pt,minimum size=1.5mm},
  sqctrl/.style={draw,fill=white,inner sep=1pt,minimum size=4.2mm,font=\scriptsize},
  targ/.style={circle,draw,fill=white,inner sep=0pt,minimum size=2.6mm},
  cl/.style={double,double distance=0.8pt},
  lab/.style={font=\small},
  slab/.style={font=\scriptsize},
  stage/.style={draw=qframe,line width=0.8pt,rounded corners=3pt},
  stitle/.style={font=\sffamily\small,text=qink},
  flow/.style={draw=qink,line width=1pt,-{Triangle[length=2.4mm,width=2.1mm]}},
  sgate/.style={rounded corners=2.5pt,line width=1pt,minimum width=11.5mm,minimum height=8mm,text=qink},
  stag/.style={draw=qframe,line width=0.6pt,rounded corners=2pt,inner xsep=5pt,inner ysep=2.6pt,
               font=\sffamily\footnotesize,text=qmuted},
}
\newcommand{\bundle}[3]{\draw (#1-0.07,#2-0.12)--(#1+0.07,#2+0.12);\node[font=\scriptsize,above] at (#1,#2+0.07) {#3};}
\newcommand{\oplusat}[3]{\node[targ] (#1) at (#2,#3) {};\draw (#1.north)--(#1.south);\draw (#1.west)--(#1.east);}
\newcommand{\metersymbol}[2]{\draw ($(#1,#2)+(-0.2,-0.09)$) arc (160:20:0.213);
  \draw[-{Stealth[length=1.3mm]}] ($(#1,#2)+(0,-0.12)$)--($(#1,#2)+(0.16,0.17)$);}
\newcommand{\discardat}[2]{\draw (#1,#2-0.16)--(#1,#2+0.16);\draw (#1+0.07,#2-0.105)--(#1+0.07,#2+0.105);\draw (#1+0.14,#2-0.05)--(#1+0.14,#2+0.05);}
\newcommand{\schemerow}[4]{%
\begin{scope}[yshift=#1]
 \draw[stage] (1.05,-1.12) rectangle (5.05,1.12);
 \draw[stage] (6.00,-1.12) rectangle (10.70,1.12);
 \draw[stage] (11.65,-1.12) rectangle (15.75,1.12);
 \node[stitle] at (3.05,0.80) {binary measurement};
 \node[stitle] at (8.35,0.80) {mixed unitary channel};
 \node[stitle] at (13.70,0.80) {post-processing};
 \draw[flow] (0.50,0)--(1.05,0);
 \draw[flow] (1.05,0)--(6.00,0);
 \draw[flow] (6.00,0)--(11.65,0);
 \draw[flow] (11.65,0)--(16.75,0);
 \node[circle,draw=qteal,fill=qtealfill,line width=0.9pt,minimum size=4.4mm,inner sep=0pt] at (0.30,0) {};
 \fill[qteal] (0.30,-0.02) circle (0.5mm); \draw[qteal,line width=0.8pt] (0.30,-0.02)--(0.30,0.12);
 \node[text=qink] at (0.30,0.50) {$\rho$};
 \node[stitle,text=qmuted] at (16.35,0.42) {output};
 \node[sgate,draw=qorange,fill=qorangefill] at (3.05,0) {};
 \draw[qink,line width=0.9pt] (2.75,-0.14) arc (180:0:0.30);
 \draw[qink,line width=0.9pt] (3.05,-0.14)--(3.05,0.20); \fill[qink] (3.05,-0.14) circle (0.55mm);
 \node[stag] at (3.05,-0.72) {#2};
 \node[sgate,draw=qteal,fill=qtealfill] at (8.35,0) {$U_i$};
 \node[text=qink] at (8.35,-0.70) {\small$\frac1k\sum_{i=1}^{k}U_i(\,\cdot\,)U_i^\dagger$};
 \node[sgate,draw=qframe,fill=white] at (13.70,0) {#3};
 \node[stag] at (13.70,-0.72) {#4};
 \draw[qorange,line width=0.7pt,double,double distance=1.1pt] (3.05,-1.12)--(3.05,-1.46)--(13.70,-1.46)--(13.70,-1.30);
 \fill[qorange] (13.70,-1.12)--(13.56,-1.34)--(13.84,-1.34)--cycle;
 \node[font=\sffamily\footnotesize,text=qorange] at (8.35,-1.72) {measurement outcome};
\end{scope}}

\usepackage{hyperref}
\definecolor{darkred}  {rgb}{0.5,0,0}
\definecolor{darkblue} {rgb}{0,0,0.5}
\definecolor{darkgreen}{rgb}{0,0.5,0}
\hypersetup{
  colorlinks = true,
  urlcolor  = blue,         % color of external links
  linkcolor = darkblue,     % color of internal links
  citecolor = darkgreen,    % color of links to bibliography
  filecolor = darkred       % color of file links
}

\newtheorem{theorem}{Theorem}
\newtheorem{lemma}{Lemma}
\newtheorem{corollary}{Corollary}
\newtheorem{proposition}{Proposition}

\begin{document}
\title{Constructive examples of superadditivity of classical communication\\ via quantum error correcting codes}

\author{Peixue Wu}
\email[Contact author: ]{wpeixue@syr.edu}
\affiliation{Department of Mathematics, Syracuse University, Syracuse, New York, USA}
\affiliation{Institute for Quantum and Information Science, Syracuse University, Syracuse, New York, USA}

\begin{abstract}
Entangled inputs can increase the rate of classical communication over a quantum channel, but the deterministic examples known so far require enormous systems. We propose a new construction based on quantum error correction codes. The input is tested via a quantum code, sent through a mixture of unitary errors, and replaced by the maximally mixed state if the test fails. The minimum output entropy of this channel is not additive when the errors are approximately distinguishable on every codeword and the rate of the code is far beyond the quantum Hamming bound, and we express this balance relation by an inequality involving code rate and correctability. As an example, we present a stabilizer code with five checks on 50 qubits and $2^{17}$ deterministic unitary errors that satisfy this inequality, thereby establishing a deterministic construction on a 50-qubit system, significantly improving the previously established system size.
\end{abstract}
\maketitle

\emph{Introduction.---}
A fundamental question in quantum information is whether entangling the inputs to independent uses of a quantum channel can increase the rate of classical communication.
For a quantum channel $\Phi$, its one-shot Holevo information
$\chi_{\max}(\Phi)$ is the optimal asymptotic rate achievable with
product-state codewords and collective
decoding~\cite{Holevo1998,SchumacherWestmoreland1997}.
Allowing entangled codewords gives the classical capacity
\begin{equation}
    \mathcal C(\Phi)
    = \lim_{N\rightarrow \infty}\frac{1}{N}\chi_{\max}(\Phi^{\otimes N}).
\end{equation}
The additivity problem asks whether entangled encoding can raise
this rate above $\chi_{\max}(\Phi)$, that is, whether there exists
a channel for which $\mathcal C(\Phi)>\chi_{\max}(\Phi)$.

Additivity, $\mc C(\Phi)=\chi_{\max}(\Phi)$, was long expected to hold for all channels. It was supported by analytical and numerical
studies~\cite{AmosovHolevoWerner2000,KingRuskai2001,OsawaNagaoka2001} and proved for entanglement-breaking~\cite{Shor2002}, unital qubit~\cite{King2002}, depolarizing~\cite{King2003}, and,
recently, (generalized) amplitude-damping channels~\cite{TangZhuBaiWang2026,Fang2026,OAI}, all qubit-to-qubit channels and phase-covariant channels~\cite{Kitamura2026,Wu2026}.

Hastings' landmark result~\cite{Hastings2009}, however, established the \emph{existence} of finite-dimensional channels with $\mc C(\Phi) > \chi_{\max}(\Phi)$. His result relies on a probabilistic argument using Haar-random unitaries. Recently, deterministic examples of nonadditivity were constructed~\cite{LovitzWu2026,ZhenZhuChenWang2026,ChengLovitzWu2026,shou2026,ZhenChenWang2026}. All of them rely on permutation unitaries and require enormous system sizes, of the order of $10^{24}$ input qubits for the explicit channels in~\cite{ChengLovitzWu2026,shou2026} and still about $3.8\times10^{7}$ input qubits for the closed-form channel in~\cite{ZhenChenWang2026}, which is beyond the scope of near-term fault-tolerant quantum computers.

In this Letter, we propose a framework based on quantum error correction, which leads to examples on much smaller systems. We present a channel acting on 50 qubits, defined by a deterministic rule, for which nonadditivity holds. As in the previous works, we use the minimum output entropy $\Smin(\Phi)=\min_\rho S(\Phi(\rho))$, where $S$ is the von Neumann entropy. Shor~\cite{Shor2004,Shor2004Erratum} showed that a channel with $\Smin(\Phi\otimes\Phi)<2\,\Smin(\Phi)$ gives rise to a channel with $\mc C>\chi_{\max}$.

\begin{figure*}[t]
\centering
\resizebox{0.97\textwidth}{!}{%
 \begin{tikzpicture}[x=1cm,y=1cm]
  \schemerow{0cm}{\ding{51}\ \,accept}{$\mathcal D^{0}$}{\ding{51}\ \,accept: do nothing}
  \schemerow{-3.32cm}{\ding{55}\ \,reject}{$\mathcal D^{1}$}{\ding{55}\ \,reject: replace by $\mathbb I_n/n$}
 \end{tikzpicture}%
}
\caption{The channel $\Phi_P$ in \eqref{eq:channel}. The input is tested for membership in the code by the binary measurement $\{P,\mb I-P\}$ and is then sent through the mixed unitary channel $\Phi$. If the test accepts (top), the output is left unchanged, that is, $\mc D^0$ is the identity. If the test rejects (bottom), the output is replaced by the maximally mixed state, $\mc D^1(Y)=\Tr(Y)\,\mb I_n/n$.}
\label{fig:scheme}
\end{figure*}
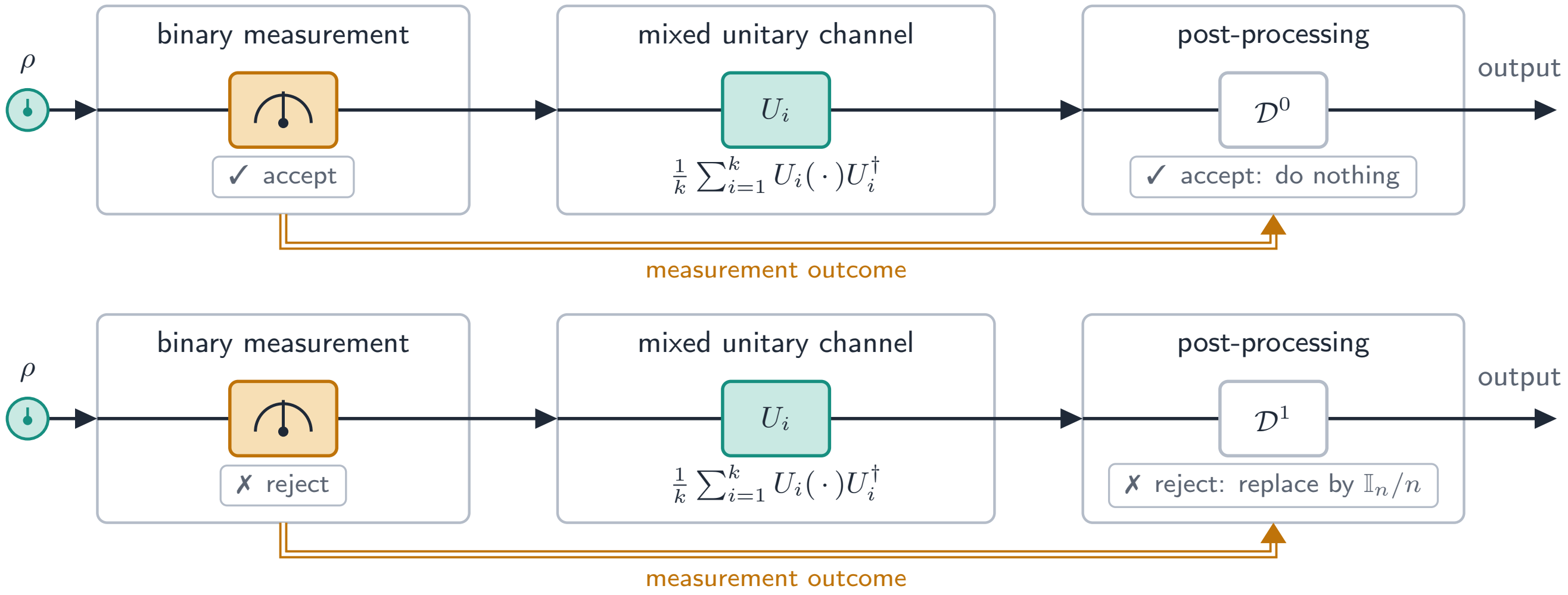

\emph{Code test and feedforward.---}
Our construction involves a quantum error correcting code, which is a subspace of $\C^n$. We describe it by the orthogonal projection
$P\ne0$ onto it and call the unit vectors in $\ran P$ codewords. Let $U_1,\ldots,U_k$ be unitaries on $\C^n$ with $k\ge2$. We regard them as errors that occur with equal
probability, so that the noise is the mixed unitary channel
\[
  \Phi(X)=\frac1k\sum_{i=1}^k U_i X U_i^\dagger .
\]
Before the state is sent through the noise, we perform a code test, that is, the binary measurement $\{P,\mb I-P\}$. If the outcome is $0$ (accept, the state has been projected onto the code), we do nothing after the noise. If the outcome is $1$ (reject), we replace the output of the noise by the maximally mixed state. An illustration is given in Fig.~\ref{fig:scheme}. This measurement with classical feedforward~\cite{ChengLovitzWu2026} defines the channel
\begin{equation}
  \Phi_P(X)=\Phi(PXP)+\Tr[(\mb I-P)X]\,\frac{\mb I_n}{n}.
  \label{eq:channel}
\end{equation}
For a stabilizer code, the code test is the syndrome measurement: one measures the checks and accepts if all outcomes are trivial. It does not matter that this measurement also distinguishes the nontrivial syndromes, since a rejected state is replaced in any case.

A key observation is that nonadditivity requires a balance between two properties of the code. On the one hand, the errors should be nearly distinguishable on every codeword. We measure the deviation of a code from this property by
\begin{equation}
 C_{\bU}(P)^2:=\sup_{\psi}\,\sum_{i\ne j}\bigl|\langle U_i\psi,U_j\psi\rangle\bigr|^2,
 \label{eq:overlap}
\end{equation}
where the supremum is over all codewords $\psi$, and we call $C_{\bU}(P)$ the Knill--Laflamme defect of the code. Indeed, $C_{\bU}(P)=0$ holds if and only if $PU_i^\dagger U_jP=\delta_{ij}P$ for all $i,j$, which is the Knill--Laflamme condition~\cite{KnillLaflamme1997} of a nondegenerate code: the errors map the code to mutually orthogonal subspaces, so that the error can be identified and undone. On the other hand, the rate $r=\rank(P)/n$ of the code should be large. Note that $r$ is the ratio of the dimensions of the code and of the physical space, not the ratio of the numbers of qubits. The two properties compete. Indeed, $k$ mutually orthogonal copies of the code fit into $\C^n$ only if $r\le1/k$, which is the quantum Hamming bound~\cite{Gottesman1996}, and beyond this bound the defect cannot vanish, $C_{\bU}(P)^2\ge(kr-1)/(k-1)$~\cite{Supplement}. A small defect still means that the error can be identified on each codeword: the square-root measurement~\cite{HausladenWootters1994} of its error images succeeds with probability at least $1-C_{\bU}(P)^2/k$~\cite{Supplement}. Our criterion states how small the defect has to be at a given rate.

In the following, $\overline{\Psi}$ denotes the channel obtained from a channel $\Psi$ by entrywise complex conjugation of its Kraus operators, all logarithms are natural, and
$\Db(a\|b)=a\log\frac ab+(1-a)\log\frac{1-a}{1-b}$ is the binary relative entropy.

\begin{theorem}[Nonadditivity from a code]\label{thm:main}
Suppose $r=\rank(P)/n\ge1/k$ and denote $C=C_{\bU}(P)$. Then
\begin{align}
 \Smin(\Phi_P)&\ge \log k-\log\Bigl(1+\frac{C^2}{k}\Bigr),\label{eq:one}\\
 \Smin(\Phi_P\otimes\overline{\Phi_P})&\le 2\log k-\frac1k\,\Db\bigl(r\,\big\|\,1/k\bigr).\label{eq:two}
\end{align}
If moreover $C\le c\le1$, then
\begin{equation}
 \Smin(\Phi_P)\ge\log k-\frac{L(c)}{k},
 \label{eq:one-sharp}
\end{equation}
where $L(c)=c+(1-c)\log(1-c)$ and $L(1)=1$.
In particular, $2\Smin(\Phi_P)>\Smin(\Phi_P\otimes\overline{\Phi_P})$ whenever $\Db(r\|1/k)>2L(c)$.
\end{theorem}

Therefore, to see nonadditivity, we should construct errors $U_1,\ldots,U_k$ and a code $P$ such that the Knill--Laflamme defect and the rate satisfy $\Db(r\|1/k)>2L(c)$. The one-copy bounds \eqref{eq:one} and \eqref{eq:one-sharp} say that the output entropy is close to $\log k$ if the errors are almost distinguishable on every codeword, while the two-copy bound \eqref{eq:two} improves on $2\log k$ only beyond the Hamming bound. Since $r[\log(kr)-1]\le\Db(r\|1/k)\le r\log(kr)$, the criterion requires $k>r^{-1}\exp(2L(c)/r)$, and it holds as soon as
\begin{equation}
 k>\frac1r\exp\Bigl(1+\frac{2L(c)}{r}\Bigr).
 \label{eq:k-threshold}
\end{equation}
Thus a defect $c$ at rate $r$ has to be compensated by a number of errors which is exponential in $L(c)/r$. The proof of Theorem~\ref{thm:main} is given in the Supplemental Material~\cite{Supplement}, and its main steps are sketched below.

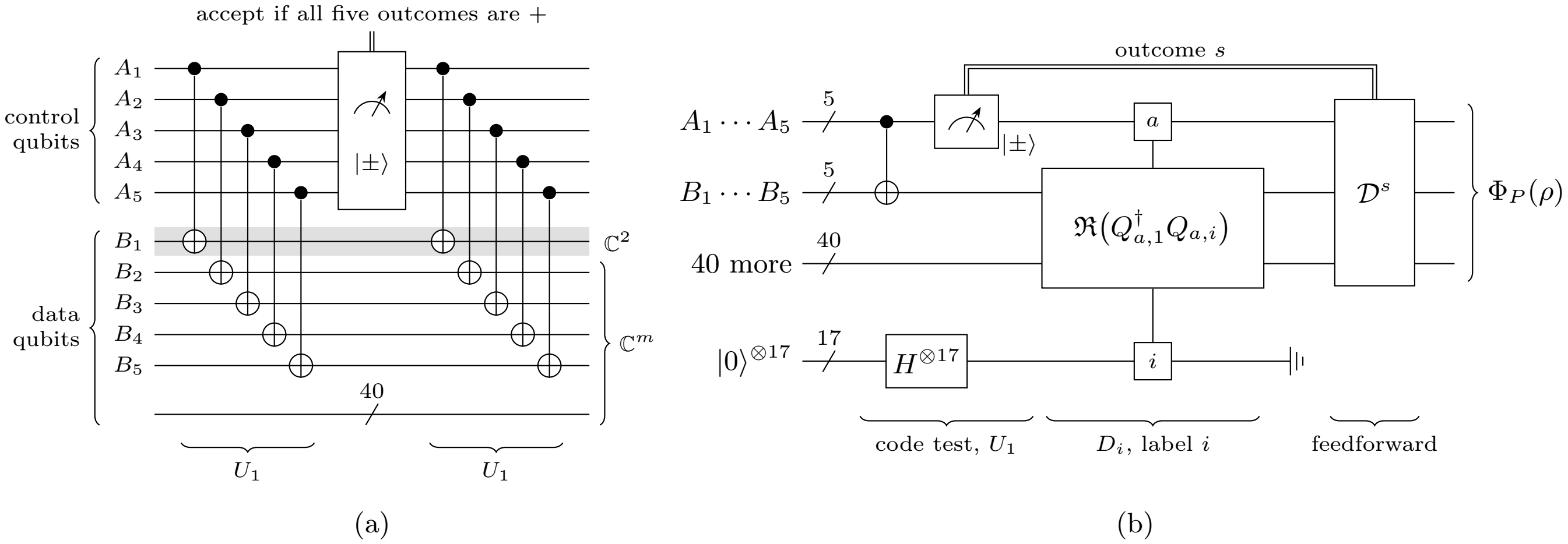
\begin{figure*}[t]
\centering
\resizebox{\textwidth}{!}{%
 \begin{tikzpicture}[x=1cm,y=1cm]
  % ---------------- (a) the 50 qubits and the code test
  \fill[black!12] (0,1.49) rectangle (4.9,1.81);
  \foreach \j/\y in {1/3.60,2/3.25,3/2.90,4/2.55,5/2.20} {\draw (0,\y)--(4.9,\y); \node[left,slab] at (0,\y) {$A_\j$};}
  \foreach \j/\y in {1/1.65,2/1.30,3/0.95,4/0.60,5/0.25} {\draw (0,\y)--(4.9,\y); \node[left,slab] at (0,\y) {$B_\j$};}
  \draw (0,-0.30)--(4.9,-0.30); \bundle{2.45}{-0.30}{40}
  \draw[decorate,decoration={brace,amplitude=3pt}] (-0.62,2.08)--(-0.62,3.72) node[midway,left=3pt,slab,align=right] {control\\qubits};
  \draw[decorate,decoration={brace,amplitude=3pt}] (-0.62,-0.42)--(-0.62,1.77) node[midway,left=3pt,slab,align=right] {data\\qubits};
  \node[right,slab] at (4.95,1.65) {$\C^2$};
  \draw[decorate,decoration={brace,amplitude=3pt}] (5.02,1.42)--(5.02,-0.42) node[midway,right=3pt,slab] {$\C^m$};
  % the five CNOT gates A_j -> B_j, the measurement of the control qubits, and the CNOT gates again
  \foreach \j/\ya/\yb in {1/3.60/1.65,2/3.25/1.30,3/2.90/0.95,4/2.55/0.60,5/2.20/0.25} {
    \node[ctrl] (c\j) at (0.15+0.3*\j,\ya) {}; \oplusat{t\j}{0.15+0.3*\j}{\yb} \draw (c\j)--(t\j);
    \node[ctrl] (d\j) at (2.95+0.3*\j,\ya) {}; \oplusat{u\j}{2.95+0.3*\j}{\yb} \draw (d\j)--(u\j);
  }
  \node[gate,minimum width=7.6mm,minimum height=17.8mm] (M) at (2.45,2.90) {};
  \metersymbol{2.45}{3.18}
  \node[slab] at (2.45,2.52) {$\lvert\pm\rangle$};
  \draw[cl] (M.north)--(2.45,4.02);
  \node[slab,above] at (2.45,3.98) {accept if all five outcomes are $+$};
  \draw[decorate,decoration={brace,mirror,amplitude=3pt}] (0.30,-0.62)--(1.80,-0.62) node[midway,below=3pt,slab] {$U_1$};
  \draw[decorate,decoration={brace,mirror,amplitude=3pt}] (3.10,-0.62)--(4.60,-0.62) node[midway,below=3pt,slab] {$U_1$};
  \node[lab] at (2.45,-1.55) {(a)};
  % ---------------- (b) the channel on 50 qubits
  \begin{scope}[shift={(7.3,0)}]
   \def\yA{3.0}\def\yB{2.2}\def\yR{1.4}\def\yE{0.3}
   \node[left,lab] at (0,\yA) {$A_1\cdots A_5$};
   \node[left,lab] at (0,\yB) {$B_1\cdots B_5$};
   \node[left,lab] at (0,\yR) {40 more};
   \node[left,lab] at (0,\yE) {$\lvert0\rangle^{\otimes17}$};
   \foreach \y in {\yA,\yB,\yR} \draw (0,\y)--(7.35,\y);
   \draw (0,\yE)--(5.5,\yE); \discardat{5.5}{\yE}
   \bundle{0.3}{\yA}{5} \bundle{0.3}{\yB}{5} \bundle{0.3}{\yR}{40} \bundle{0.3}{\yE}{17}
   % code test: the CNOT gates and the measurement of the control qubits
   \node[ctrl] (c) at (0.95,\yA) {}; \oplusat{t}{0.95}{\yB} \draw (c)--(t);
   \node[gate,minimum width=7.2mm] (m) at (1.85,\yA) {}; \metersymbol{1.85}{\yA}
   \node[slab,anchor=north west] at (2.12,\yA-0.02) {$\lvert\pm\rangle$};
   % label register and the rotation selected by the control qubits
   \node[gate] at (1.4,\yE) {$H^{\otimes17}$};
   \node[sqctrl] (ca) at (3.95,\yA) {$a$};
   \node[sqctrl] (ci) at (3.95,\yE) {$i$};
   \node[gate,minimum width=25mm,minimum height=13.5mm] (R) at (3.95,1.8) {$\rf\bigl(Q_{a,1}^\dagger Q_{a,i}\bigr)$};
   \draw (ca)--(R); \draw (ci)--(R);
   % feedforward
   \node[gate,minimum width=9mm,minimum height=21mm] (D) at (6.45,2.2) {$\mathcal D^{s}$};
   \draw[cl] (m.north)--(1.85,3.62)--(6.45,3.62)--(D.north);
   \node[slab,above] at (4.15,3.62) {outcome $s$};
   \draw[decorate,decoration={brace,amplitude=3pt}] (7.5,3.2)--(7.5,1.2) node[midway,right=3pt,lab] {$\Phi_P(\rho)$};
   % stages
   \draw[decorate,decoration={brace,mirror,amplitude=3pt}] (0.65,-0.32)--(2.60,-0.32) node[midway,below=3pt,slab] {code test, $U_1$};
   \draw[decorate,decoration={brace,mirror,amplitude=3pt}] (2.75,-0.32)--(5.15,-0.32) node[midway,below=3pt,slab] {$D_i$, label $i$};
   \draw[decorate,decoration={brace,mirror,amplitude=3pt}] (5.95,-0.32)--(6.95,-0.32) node[midway,below=3pt,slab] {feedforward};
   \node[lab] at (3.75,-1.55) {(b)};
  \end{scope}
 \end{tikzpicture}%
}
\caption{The 50-qubit example. (a) The 50 qubits and the code test. Each horizontal line is a qubit, and the lowest line stands for 40 qubits. The control qubits $A_1,\ldots,A_5$ are paired with the data qubits $B_1,\ldots,B_5$ by the checks $X_{A_j}X_{B_j}$ of the code \eqref{eq:code}. The data qubits form $\C^2\otimes\C^m$ with $m=2^{44}$, where $\C^2$ is the qubit $B_1$. The five CNOT gates $U_1$ map the checks to $X_{A_j}$, each control qubit is measured in the basis $\ket\pm$, and the gates $U_1$ are applied again. (b) Circuit for the channel $\Phi_P$. The last gates $U_1$ of the code test cancel against the gates $U_1$ of the error $U_i=D_iU_1$ in \eqref{eq:Di}. The label $i$ is carried by 17 qubits in the uniform superposition, which select the rotation together with the control qubits and are then discarded. The outcome is $s=0$ if all five control qubits are found in $\ket+$. Finally $\mc D^0$ is the identity and $\mc D^1$ replaces the 50 qubits by the maximally mixed state.}
\label{fig:fifty}
\end{figure*}

\emph{A code on 50 qubits.---}
We now present a code and errors on 50 qubits which satisfy the criterion. The 50 qubits are divided into five control qubits $A_1,\ldots,A_5$ and 45 data qubits, the first five of which are denoted by $B_1,\ldots,B_5$, see Fig.~\ref{fig:fifty}(a). Thus $n=2^{50}$. We write the space of the data qubits as $\C^2\otimes\C^m$ with $m=2^{44}$, where $\C^2$ is the qubit $B_1$ and $\C^m$ consists of the other 44 data qubits.

The code is the stabilizer code~\cite{Gottesman1997} with the five checks $X_{A_j}X_{B_j}$,
\begin{equation}
 P=\prod_{j=1}^5\frac{\mb I+X_{A_j}X_{B_j}}{2}.
 \label{eq:code}
\end{equation}
Its rank is $2^{45}$, hence its rate is $r=1/32$. To implement the code test, let $U_1$ be the product of the five CNOT gates with control $A_j$ and target $B_j$. Conjugation with these gates maps $X_{A_j}X_{B_j}$ to $X_{A_j}$, hence
\begin{equation}
 P=U_1\bigl[(\ket+\bra+)^{\otimes5}\otimes\mb I\bigr]U_1 .
 \label{eq:decode}
\end{equation}
In other words, the codewords are the vectors $U_1(\ket+^{\otimes5}\otimes\xi)$ for unit vectors $\xi$ of the data qubits. The code test consists of the gates $U_1$, a measurement of each control qubit in the basis $\ket\pm$, and the gates $U_1$ again, and it accepts if all five outcomes are $+$.

\begin{figure}[t]
\centering
\resizebox{\columnwidth}{!}{%
 \begin{tikzpicture}[x=1cm,y=1cm]
  \def\ya{0}\def\yb{-0.55}\def\yc{-1.1}\def\yd{-1.65}\def\ye{-2.2}\def\yf{-2.75}
  \foreach \y/\l in {\ya/1,\yb/2,\yc/3,\ye/\ell{-}1,\yf/\ell} \node[left,slab] at (0,\y) {$\l$};
  \node[slab] at (-0.2,\yd+0.07) {$\vdots$};
  \foreach \y in {\ya,\yb,\yc,\ye,\yf} \draw (0,\y)--(1.5,\y);
  \node[gate,minimum width=10mm,minimum height=32mm] at (0.75,-1.375) {$Q^{(\ell)}$};
  \node[lab] at (1.8,-1.375) {$=$};
  \foreach \y in {\ya,\yb,\yc,\ye,\yf} \draw (2.1,\y)--(7.75,\y);
  \node[gate,minimum width=12.5mm,minimum height=26.5mm] at (2.95,-1.65) {$Q^{(\ell-1)}$};
  \node[gate,minimum height=10mm] at (4.05,-0.275) {$G_1$};
  \node[gate,minimum height=10mm] at (4.75,-0.825) {$G_2$};
  \node[font=\small] at (5.4,-1.6) {$\ddots$};
  \node[gate,minimum height=10mm] at (6.15,-2.475) {$G_{\ell-1}$};
  \foreach \y/\l in {\ya/1,\yb/2,\yc/3,\ye/{\ell-1},\yf/\ell} \node[gate,minimum height=4.3mm,minimum width=8.2mm,font=\scriptsize] at (7.2,\y) {$\zeta_{\l}$};
  \node[slab] at (7.2,\yd+0.07) {$\vdots$};
 \end{tikzpicture}%
}
\caption{One step of the iteration \eqref{eq:rotation}, which defines the unitaries $Q_{a,i}$. The horizontal lines are the coordinates of $\C^\ell$, not qubits, and time runs from left to right. The matrix $Q^{(\ell-1)}$ acts on the last $\ell-1$ coordinates. It is followed by the rotations $G_1,\ldots,G_{\ell-1}$ of adjacent coordinates and by the phases $\zeta_1,\ldots,\zeta_\ell$.}
\label{fig:iteration}
\end{figure}
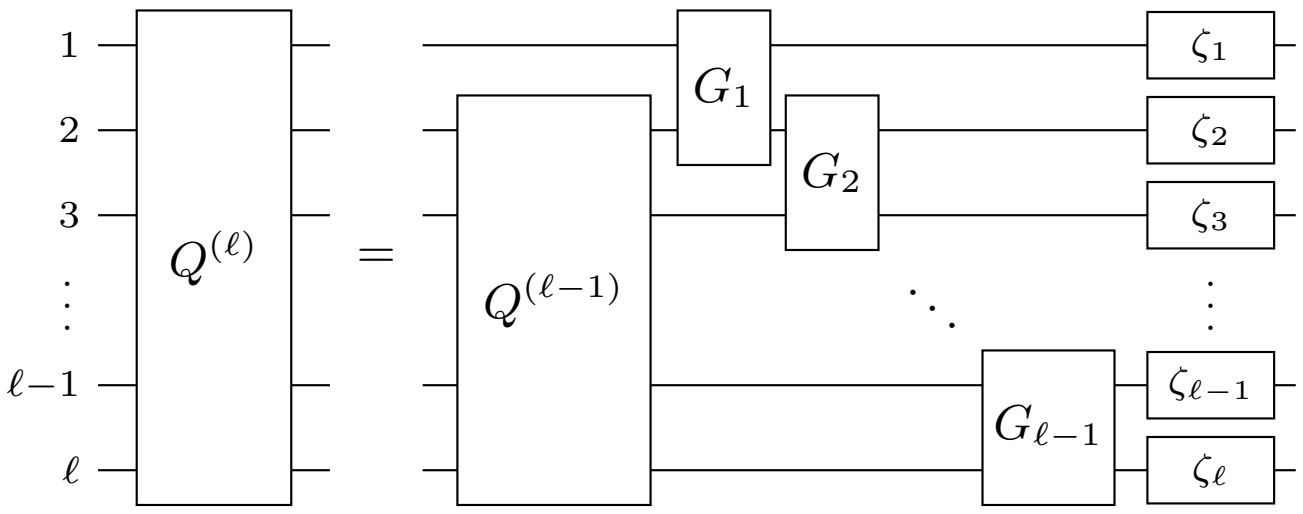

\emph{The errors.---}
We take $k=2^{17}$ errors. They are the real orthogonal matrices
\begin{equation}
 U_i=\sum_{a\in\{0,1\}^5}\ket a\bra a\otimes\rf\bigl(Q_{a,1}^\dagger Q_{a,i}\bigr)\,F_a,
 \quad 1\le i\le k,
 \label{eq:errors}
\end{equation}
where $\ket a$ is the computational basis of the control qubits and the second factor acts on the data
qubits. The three objects in \eqref{eq:errors} are defined as follows. First, the operator $F_a$ flips the qubit $B_j$ if $a_j=1$,
\begin{equation}
 F_a=X_{B_1}^{a_1}X_{B_2}^{a_2}\cdots X_{B_5}^{a_5}.
 \label{eq:F}
\end{equation}
Second, $\rf$ is the real representation of a complex $m\times m$ matrix $T$ on $\C^2\otimes\C^m$,
\begin{equation}
 \rf(T)=\begin{pmatrix}\operatorname{Re} T&-\operatorname{Im} T\\
                       \operatorname{Im} T& \operatorname{Re} T\end{pmatrix}.
 \label{eq:rf}
\end{equation}
It maps unitaries to real orthogonal matrices, which makes the errors real and gives $\overline{\Phi_P}=\Phi_P$. Third, $Q_{a,i}$ with $a\in\{0,1\}^5$ and $1\le i\le k$ are $2^{22}$ unitary matrices of size $m$. Each of them is a product of plane rotations and phases, namely the last matrix $Q_{a,i}=Q^{(m)}$ of the iteration
\begin{equation}
\begin{aligned}
 Q^{(1)}&=(\zeta_1),\\
 Q^{(\ell)}&=\operatorname{diag}(\zeta_1,\ldots,\zeta_\ell)\,
 G_{\ell-1}\cdots G_1\,\bigl(1\oplus Q^{(\ell-1)}\bigr)
\end{aligned}
 \label{eq:rotation}
\end{equation}
for $2\le\ell\le m$, see Fig.~\ref{fig:iteration}. Here $G_j$ is the identity except on the coordinates $j,j+1$, where it is the rotation
\[
 \begin{pmatrix} c_j&-s_j\\s_j&c_j\end{pmatrix},
 \quad c_j=\epsilon_j\sqrt{z_j},\quad s_j=\delta_j\sqrt{1-z_j}.
\]
The phases $\zeta_j$ of modulus one, the numbers $z_j\in[0,1]$ and the signs
$\epsilon_j,\delta_j=\pm1$ are parameters. There is a separate set of parameters for every level
$\ell$ and for every pair $(a,i)$, and their values are fixed below.

For $i=1$ the rotation in \eqref{eq:errors} is trivial, so the first error is $\sum_a\ket a\bra a\otimes F_a$, which is the product $U_1$ of the five CNOT gates introduced above. In general,
\begin{equation}
 U_i=D_iU_1,\quad D_i=\sum_a\ket a\bra a\otimes\rf\bigl(Q_{a,1}^\dagger Q_{a,i}\bigr),
 \label{eq:Di}
\end{equation}
that is, the CNOT gates are followed by a rotation of the data qubits which is selected by the control qubits. Combined with the code test, this gives the circuit for $\Phi_P$ in Fig.~\ref{fig:fifty}(b). As in~\cite{ChengLovitzWu2026}, the label $i$ is carried by a register of 17 qubits, which is prepared in the uniform superposition by Hadamard gates and discarded at the end.

The role of the code is the following. By \eqref{eq:decode}, the map $J\xi=U_1(\ket+^{\otimes5}\otimes\xi)$ is an isometry from the data qubits onto the code, and after the gates $U_1$ the control qubits of a codeword are in the uniform superposition of the 32 strings $a$. Then via direct computation, we have
\begin{equation}
 J^\dagger U_i^\dagger U_jJ=\rf(A_{ij}),\quad
 A_{ij}=\frac1{32}\sum_{a}Q_{a,i}^\dagger Q_{a,j}.
 \label{eq:compression}
\end{equation}
Hence, on the code, the relative error $U_i^\dagger U_j$ acts as the average of 32 unitaries. This averaging makes the defect small, although the rate $1/32$ exceeds the Hamming bound $2^{-17}$ by the factor $2^{12}$. For instance, the norm of an average of 32 independent Haar distributed unitaries tends to $2\sqrt{31}/32\approx0.35$ as $m\to\infty$~\cite{AkemannOstrand1976,CollinsMale2014}.

\emph{Choice of the parameters.---}
If the unitaries $Q_{a,i}$ are independent and Haar distributed, then $C_{\bU}(P)\le0.433$ with probability larger than $1-2\times10^{-12}$~\cite{Supplement}. We turn this into a deterministic choice by the method of conditional expectations~\cite{AlonSpencer2016}. Each parameter takes its value in a finite list with positive weights. With $M=65m+1$, a phase takes the $M$-th roots of unity, a sign takes $\pm1$, and $z_j$ takes the $M$ nodes of Fej\'er's quadrature rule~\cite{Fejer1933} on $[0,1]$; the weights are given in~\cite{Supplement}. For a Hermitian $k\times k$ matrix $W$ with zero diagonal let
$T_W=\sum_{i\ne j}W_{ij}A_{ij}$, and let
\begin{align}
 H(Q)={}&\frac{1000\cdot3^{m-1}\cdot1001^{k^2}}{p(0.287)}\ \E_{x,W}\,p\bigl(x^\dagger T_Wx\bigr)\notag\\
          &+\frac{10^6}{m^2}\sum_{i\ne j}|\Tr A_{ij}|^2 ,
 \label{eq:H}
\end{align}
where $p(u)=\sum_{j=0}^{16m}(\theta u)^{2j}/(2j)!$ with $\theta=\frac{64}{9}(m-1)$. Here $x$ is uniformly distributed on the unit sphere of $\C^m$, and $W$ is uniformly distributed on the unit sphere $\|W\|_2=1$ of the Hermitian matrices with zero diagonal, where $\|\cdot\|_2$ is the Hilbert--Schmidt norm. Note that $H$ is a polynomial in the entries of the matrices $Q_{a,i}$ and their complex conjugates. Since $p$ is a truncation of $\cosh(\theta u)$, the first term is large as soon as some $T_W$ has an eigenvalue of large modulus.

The parameters are now fixed one after another, in the order specified in~\cite{Supplement}. Each parameter receives the first value in its list for which the mean of $H$ over the parameters not yet fixed is not larger than the weighted average of these means over the list. Every step is a finite computation with algebraic numbers.

\begin{theorem}[A 50-qubit example]\label{thm:50}
Let $P$ be the code \eqref{eq:code} on 50 qubits and let $U_1,\ldots,U_k$, $k=2^{17}$, be the errors
\eqref{eq:errors} with the parameters fixed by the rule above. Then
$C_{\bU}(P)\le0.433$, and the channel $\Phi_P$ in \eqref{eq:channel} satisfies
\begin{align*}
 &2\,\Smin(\Phi_P)-\Smin(\Phi_P\otimes\Phi_P)\\
 &\qquad\ge \frac{\Db(1/32\,\|\,2^{-17})-2L(0.433)}{2^{17}}> 4\times10^{-8}.
\end{align*}
\end{theorem}

Consequently, by Shor's construction~\cite{Shor2004,Shor2004Erratum}, the channel $\widehat{\Phi_P}$ which applies to the output of $\Phi_P$ a Pauli operator specified by 100 additional input qubits satisfies $\mc C(\widehat{\Phi_P})>\chi_{\max}(\widehat{\Phi_P})+2\times10^{-8}$~\cite{Supplement}. If the label register is kept as the output instead of the 50 qubits, the same holds for a channel with 84 input qubits and 17 output qubits~\cite{Supplement}.

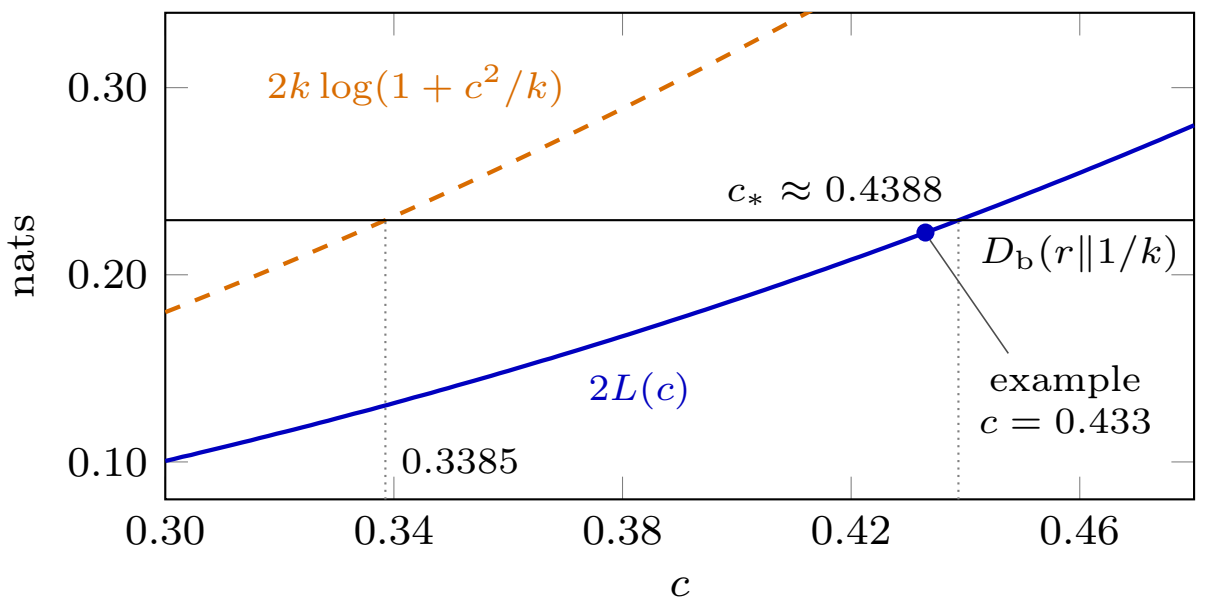
\begin{figure}[t]
\centering
\begin{tikzpicture}
\begin{axis}[
  width=0.97\columnwidth, height=4.8cm, font=\footnotesize,
  xlabel={$c$}, ylabel={nats},
  xmin=0.30, xmax=0.48, ymin=0.08, ymax=0.34,
  xtick={0.30,0.34,0.38,0.42,0.46}, ytick={0.10,0.20,0.30},
  tick label style={/pgf/number format/fixed,/pgf/number format/precision=2,/pgf/number format/fixed zerofill},
  scaled ticks=false,
]
% sharp one-copy bound
\addplot[blue!75!black,thick,domain=0.30:0.48,samples=121] {2*(x+(1-x)*ln(1-x))};
% purity bound; 2k log(1+c^2/k) differs from 2c^2 by less than 1e-6 for k=2^17
\addplot[orange!85!black,thick,dashed,domain=0.30:0.48,samples=121] {2*x^2};
% two-copy gain
\addplot[black,domain=0.30:0.48,samples=2] {0.2291810};
\draw[gray,densely dotted] (axis cs:0.4387712,0.08)--(axis cs:0.4387712,0.2291810);
\draw[gray,densely dotted] (axis cs:0.3385123,0.08)--(axis cs:0.3385123,0.2291810);
\fill[blue!75!black] (axis cs:0.433,0.2225730) circle (1.7pt);
\draw[black!70,line width=0.3pt] (axis cs:0.4338,0.2185)--(axis cs:0.4475,0.158);
\node[anchor=north,font=\scriptsize,inner sep=2pt,align=center] at (axis cs:0.4575,0.158) {example\\$c=0.433$};
\node[anchor=south east,font=\scriptsize,inner sep=2pt] at (axis cs:0.4382,0.2305) {$c_*\approx0.4388$};
\node[anchor=south west,font=\scriptsize,inner sep=2pt] at (axis cs:0.3392,0.088) {$0.3385$};
\node[anchor=north west,font=\scriptsize,inner sep=2pt,text=blue!75!black] at (axis cs:0.372,0.154) {$2L(c)$};
\node[anchor=south east,font=\scriptsize,inner sep=2pt,text=orange!85!black] at (axis cs:0.372,0.283) {$2k\log(1+c^2/k)$};
\node[anchor=north east,font=\scriptsize,inner sep=2pt] at (axis cs:0.4795,0.2275) {$\Db(r\|1/k)$};
\end{axis}
\end{tikzpicture}
\caption{The criterion of Theorem~\ref{thm:main} for $r=1/32$ and $k=2^{17}$. Nonadditivity holds where $2L(c)$ lies below $\Db(r\|1/k)=0.2292$, that is, for $c<c_*$. The dot marks the bound $c=0.433$ of Theorem~\ref{thm:50}. The purity bound \eqref{eq:one} (dashed) would require $c<0.339$.}
\label{fig:plot}
\end{figure}

\emph{Overview of the proof.---}
We first sketch the proof of Theorem~\ref{thm:main}. For a codeword $\psi$, the output $\Phi(\psi\psi^\dagger)$ has the same nonzero eigenvalues as $G_\psi/k$, where $G_\psi=(\langle U_i\psi,U_j\psi\rangle)_{i,j}$ is the Gram matrix of the error images of $\psi$. Denote the eigenvalues of $G_\psi$ by $1+z_1,\ldots,1+z_k$. Then $\sum_jz_j=0$ and $\sum_jz_j^2\le C^2$ by \eqref{eq:overlap}, and
\[
 S\bigl(\Phi(\psi\psi^\dagger)\bigr)=\log k-\frac1k\sum_{j=1}^kg(z_j)
\]
with $g(z)=(1+z)\log(1+z)-z$. Since $g(z)/z^2$ is decreasing and $z_j\ge-c$, the sum is at most $g(-c)=L(c)$, which gives \eqref{eq:one-sharp}. A rejected input contributes the maximally mixed state and does not decrease the entropy. For two copies, we use the maximally entangled state $\Omega$ of the code and its complex conjugate, which passes both code tests. Its output is the uniform mixture of the $k^2$ pure states $(U_i\otimes\overline{U_j})\Omega$. The $k$ states with $i=j$ correspond to the projections $U_iPU_i^\dagger$, and the average of their mutual overlaps is at least $r$. Their mixture therefore has an eigenvalue of at least $r$ in place of $1/k$, which gives \eqref{eq:two}.

For the 50-qubit example, the criterion with $r=1/32$ and $k=2^{17}$ holds for all $c<c_*\approx0.4388$, see Fig.~\ref{fig:plot}. It remains to prove $C_{\bU}(P)\le0.433$, and this proceeds in four steps~\cite{Supplement}. First, by \eqref{eq:compression} the defect is $C_{\bU}(P)=\sup_W\|T_W\|$, where the supremum is over the unit sphere $\|W\|_2=1$. Second, for independent Haar distributed $Q_{a,i}$ the vectors $Q_{a,i}x$ are independent and uniformly distributed on the sphere, and a comparison with Gaussian vectors yields
\[
 \E\exp\bigl(\pm\theta\,x^\dagger T_Wx\bigr)\le\exp\bigl(32m\,[-\log(1-t)-t]\bigr)
\]
with $t=2/9$, for all $x$ and $W$. This implies $\E H(Q)<2\times10^{-12}$. Third, the lists are quadrature rules which are exact for polynomials of the degree of $H$, so the mean of $H$ over all lists equals its Haar mean. Hence the rule, which never increases the conditional mean, ends with $H(Q)<1$. Fourth, $H(Q)<1$ implies $C_{\bU}(P)\le0.433$. Indeed, if $\|T_W\|>0.433$ for some $W$, then $|x^\dagger T_{W'}x|>0.287$ holds for all $W'$ in a cap around $W$ and for sufficiently many vectors $x$ near a top eigenvector of $T_{W'}$, and the probability of this event is large enough to make the first term of \eqref{eq:H} at least one. Finally, Theorem~\ref{thm:main} with $c=0.433$ gives the entropy gap $5.04\times10^{-8}$.

\emph{Discussion.---}
The code test restricts the one-copy estimate, which in earlier constructions is a norm bound for the unitaries on the whole space, to the codewords. The one-copy entropy is then controlled by the Knill--Laflamme defect, the two-copy entropy by the rate, and nonadditivity follows from the single inequality $\Db(r\|1/k)>2L(c)$. This suggests to search for nonadditivity among codes far beyond the Hamming bound whose errors are still nearly distinguishable on every codeword.

Our example is small in the number of qubits, but not in the number of gates. Each error contains more than $2^{90}$ plane rotations, and the rule that fixes their angles is a finite but very long classical computation. Moreover, the entropy gap is of the order $10^{-8}$. An important goal is therefore to find codes and errors with short circuits that satisfy the criterion, and to increase the gap. Note that the rule can be replaced by any other choice of the parameters that does not increase the conditional mean of $H$, and that the errors need not be built from rotations: only the defect and the rate enter Theorem~\ref{thm:main}.

\emph{Acknowledgement.---}
The authors used GPT-6 Astra, GPT-6.2 Astra and Claude Opus 5.5 interactively during the preparation of this manuscript, including to obtain an initial proof of the main result. The authors
subsequently verified and simplified this proof and take
full responsibility for the correctness, exposition, and
attribution of the work. All mathematical proofs have
been formally verified in Lean~\cite{wu_lean}.

\bibliographystyle{marcotomPB-appearance}
% Suppress only the bibliography's contents entry.
\let\OriginalAddContentsLine\addcontentsline
\renewcommand{\addcontentsline}[3]{}
\bibliography{qecc_letter}
\let\addcontentsline\OriginalAddContentsLine

\clearpage

\onecolumngrid
\renewcommand{\appendixname}{Section}
\appendix

\vspace*{1cm}
\begin{center}
    {\Large\bfseries Supplemental Material: Constructive examples of superadditivity of classical communication via quantum error correcting codes}
\end{center}
\vspace{1cm}
\setcounter{page}{1}
This supplement provides complete proofs of the results in the Letter. Throughout, $\|X\|$ is the operator norm, $\|X\|_2=(\Tr X^\dagger X)^{1/2}$ is the Hilbert--Schmidt norm, all logarithms are natural, and $S(\sigma)=-\Tr(\sigma\log\sigma)$ is the von Neumann entropy. As in the Letter, $U_1,\ldots,U_k$ are unitaries on $\C^n$ with $k\ge2$, $\Phi(X)=\frac1k\sum_{i=1}^kU_iXU_i^\dagger$, the code is given by an orthogonal projection $P\ne0$ of rank $d$ and rate $r=d/n$, and the codewords are the unit vectors in $\ran P$.

% The general bounds of Theorem~\ref{thm:main}, including the rejection outcome and the cases $c=0$ and
% $c=1$, are verified in Lean (theorem \texttt{revised\_core} in the namespace
% \texttt{SmallEntropyCodes}). The theorem \texttt{fifty\_qubit\_gap} verifies the entropy gap of
% Theorem~\ref{thm:50} for real unitaries and a real projection of the stated dimensions and rank,
% assuming the inequality $C_{\bU}(P)\le0.433$. The construction of the matrices $Q_{a,i}$, the proof
% of this inequality in Lemmas~\ref{lem:average}--\ref{lem:below-one}, Proposition~\ref{prop:supp-defect}, and the passage to the classical capacity in Lemma~\ref{lem:supp-extension} and Corollary~\ref{cor:supp-capacity} are not formalized.

\tableofcontents

%%%%%%%%%%%%%%%%%%%%%%%%%%%%%%%%%%%%%%%%%%%%%%%%%%%%%%%%%%%%%%%%%%%%%%%%%%%%%%
\subsection{The Knill--Laflamme defect}
\label{subsec:supp-defect}

For a codeword $\psi$ let $G_\psi=(\langle U_i\psi,U_j\psi\rangle)_{i,j=1}^k$ be the Gram matrix of its error images $U_1\psi,\ldots,U_k\psi$. Its diagonal entries are equal to one, hence the definition \eqref{eq:overlap} of the defect reads
\begin{equation}\label{eq:supp-gram}
 C_{\bU}(P)=\sup_\psi\|G_\psi-\mb I_k\|_2 .
\end{equation}
The following proposition collects the properties of the defect which are used in the Letter.

\begin{proposition}[Properties of the defect]\label{prop:supp-defect}
Denote $C=C_{\bU}(P)$.
\begin{enumerate}
 \item We have
 \[
  C=\sup_W\Bigl\|P\Bigl(\sum_{i\ne j}W_{ij}U_i^\dagger U_j\Bigr)P\Bigr\|,
 \]
 where the supremum is over all Hermitian $k\times k$ matrices $W$ with zero diagonal and $\|W\|_2=1$.
 \item $C=0$ if and only if $PU_i^\dagger U_jP=\delta_{ij}P$ for all $i,j$. In this case $r\le1/k$.
 \item $C^2\ge(kr-1)/(k-1)$.
 \item For every codeword $\psi$, the square-root measurement~\cite{HausladenWootters1994} on the states $U_1\psi,\ldots,U_k\psi$ with equal prior probabilities identifies the error with probability at least $1-C^2/k$.
\end{enumerate}
\end{proposition}

\begin{proof}
(1) Fix a codeword $\psi$. The matrix $G_\psi-\mb I_k$ is Hermitian with zero diagonal, hence its Hilbert--Schmidt norm is the supremum of $\Tr[\overline W(G_\psi-\mb I_k)]$ over all $W$ as in the statement, since $W\mapsto\overline W$ preserves this set. Via direct computation, we have
\[
 \Tr\bigl[\overline W(G_\psi-\mb I_k)\bigr]=\sum_{i\ne j}W_{ij}\langle U_i\psi,U_j\psi\rangle
 =\Bigl\langle\psi,\Bigl(\sum_{i\ne j}W_{ij}U_i^\dagger U_j\Bigr)\psi\Bigr\rangle .
\]
The operator in the bracket is Hermitian, so the supremum of the absolute value of the right-hand side over all codewords is the norm in the statement. Taking the supremum over $W$ and using \eqref{eq:supp-gram} proves the claim.

(2) By \eqref{eq:supp-gram}, $C=0$ means $\langle\psi,U_i^\dagger U_j\psi\rangle=\delta_{ij}$ for all codewords $\psi$, which by polarization is equivalent to $PU_i^\dagger U_jP=\delta_{ij}P$. Then the $k$ subspaces $U_i\ran P$ of dimension $d$ are mutually orthogonal, hence $kd\le n$.

(3) Let $P_i=U_iPU_i^\dagger$. The Cauchy--Schwarz inequality gives
\[
 \sum_{i,j=1}^k\Tr(P_iP_j)=\Tr\Bigl[\Bigl(\sum_{i=1}^kP_i\Bigr)^2\Bigr]\ge\frac1n\Bigl(\Tr\sum_{i=1}^kP_i\Bigr)^2=\frac{k^2d^2}{n},
\]
and therefore $\sum_{i\ne j}\Tr(P_iP_j)\ge kd(kr-1)$. Let $M_{ij}=PU_i^\dagger U_jP$, so that $\|M_{ij}\|_2^2=\Tr(P_iP_j)$ and $M_{ji}=M_{ij}^\dagger$. The $k(k-1)$ matrices $(E_{ij}+E_{ji})/\sqrt2$ and $\mathrm i(E_{ij}-E_{ji})/\sqrt2$, $i<j$, are admissible in (1), where $E_{ij}$ are the matrix units. For these matrices the operators in (1) are $(M_{ij}+M_{ij}^\dagger)/\sqrt2$ and $\mathrm i(M_{ij}-M_{ij}^\dagger)/\sqrt2$, and the sum of the squares of their Hilbert--Schmidt norms is
\[
 \sum_{i<j}2\,\|M_{ij}\|_2^2=\sum_{i\ne j}\Tr(P_iP_j)\ge kd(kr-1).
\]
Hence one of these operators has Hilbert--Schmidt norm at least $\sqrt{d(kr-1)/(k-1)}$. Its rank is at most $d$, so its operator norm is at least $\sqrt{(kr-1)/(k-1)}$, and (1) gives the claim.

(4) Let $G=G_\psi$. The square-root measurement identifies the $i$-th state with probability $\bigl((G^{1/2})_{ii}\bigr)^2$. We use the operator inequality $G^{1/2}\ge(3G-G^2)/2$, which follows from $2t-3t^2+t^4=t(t-1)^2(t+2)\ge0$ for $t\ge0$. Since $G_{ii}=1$, it gives
\[
 (G^{1/2})_{ii}\ge1-\frac12\sum_{j\ne i}|G_{ij}|^2,\qquad\text{hence}\qquad
 \bigl((G^{1/2})_{ii}\bigr)^2\ge1-\sum_{j\ne i}|G_{ij}|^2,
\]
where the second inequality is trivial if its right-hand side is negative. Averaging over $i$ and using \eqref{eq:supp-gram} proves the claim.
\end{proof}

Note that the measurement in (4) depends on the codeword. Thus a small defect means that the error can be identified on each codeword, but it does not provide a recovery map for the whole code. By (2) and (3), such a map with orthogonal syndromes exists only up to the Hamming bound $r\le1/k$, and the defect is at least of the order $\sqrt r$ for $r\gg1/k$. Moreover, after an error has acted on a codeword $\psi$, the register which records the error is in the state $G_\psi^{T}/k$, whose Hilbert--Schmidt distance to the maximally mixed state $\mb I_k/k$ is at most $C/k$.

%%%%%%%%%%%%%%%%%%%%%%%%%%%%%%%%%%%%%%%%%%%%%%%%%%%%%%%%%%%%%%%%%%%%%%%%%%%%%%
\subsection{Proof of Theorem~\ref{thm:main}}
\label{subsec:supp-main}

\begin{proof}[Proof of Theorem~\ref{thm:main}]
We first prove the one-copy bounds. Let $\psi$ be a codeword. The $n\times k$ matrix with columns
$U_i\psi/\sqrt k$ shows that $\Phi(\psi\psi^\dagger)$ and $G_\psi/k$ have the same nonzero
eigenvalues. Denote the eigenvalues of $G_\psi$ by $1+z_1,\ldots,1+z_k$. Since $G_\psi$ has unit
diagonal, \eqref{eq:supp-gram} gives
\begin{equation}
 \sum_{j=1}^k z_j=0,\qquad
 \sum_{j=1}^k z_j^2=\|G_\psi-\mb I_k\|_2^2\le C^2 .
 \label{eq:supp-gram-deviations}
\end{equation}
The von Neumann entropy is at least the R\'enyi entropy of order two, therefore
\[
 S\bigl(\Phi(\psi\psi^\dagger)\bigr)\ \ge\ -\log\Tr\bigl[\Phi(\psi\psi^\dagger)^2\bigr]
 =-\log\frac{k+\sum_jz_j^2}{k^2}\ \ge\ \log k-\log\Bigl(1+\frac{C^2}{k}\Bigr).
\]
For the sharper bound, set $g(z)=(1+z)\log(1+z)-z$ for $z\ge-1$. Using $\sum_jz_j=0$, we have
\[
 S\bigl(\Phi(\psi\psi^\dagger)\bigr)=-\sum_{j=1}^k\frac{1+z_j}{k}\log\frac{1+z_j}{k}
 =\log k-\frac1k\sum_{j=1}^kg(z_j).
\]
Taylor's formula with integral remainder gives
\[
 \frac{g(z)}{z^2}=\int_0^1\frac{1-t}{1+tz}\,dt ,
\]
and the right-hand side is decreasing in $z$. Suppose $C\le c\le1$ and $c>0$. Then $z_j\ge-c$ for every
$j$ by \eqref{eq:supp-gram-deviations}, so that $g(z_j)\le z_j^2\,g(-c)/c^2$ and
\[
 \sum_{j=1}^kg(z_j)\ \le\ \frac{g(-c)}{c^2}\sum_{j=1}^kz_j^2\ \le\ g(-c)=L(c).
\]
If $c=0$, then $G_\psi=\mb I_k$ and there is nothing to prove. This shows \eqref{eq:one} and
\eqref{eq:one-sharp} for inputs which are codewords. A general pure input $\varphi$ satisfies
$P\varphi=\sqrt s\,\psi$ for a codeword $\psi$ and $s=\|P\varphi\|^2$, and by \eqref{eq:channel}
\[
 \Phi_P(\varphi\varphi^\dagger)=s\,\Phi(\psi\psi^\dagger)+(1-s)\frac{\mb I_n}{n}.
\]
The lower bounds for $S(\Phi(\psi\psi^\dagger))$ are at most $\log n=S(\mb I_n/n)$, hence concavity of the
entropy gives the same bounds for $\Phi_P(\varphi\varphi^\dagger)$, and then for all mixed inputs.

For two copies, let $e_1,\ldots,e_d$ be an orthonormal basis of $\ran P$. We use
the input
\[
 \Omega=\frac1{\sqrt d}\sum_{s=1}^de_s\otimes\overline{e_s},
\]
which is accepted by both code tests. Therefore
\[
 (\Phi_P\otimes\overline{\Phi_P})(\Omega\Omega^\dagger)=\frac1{k^2}\sum_{i,j=1}^kv_{ij}v_{ij}^\dagger,
 \qquad v_{ij}=(U_i\otimes\overline{U_j})\,\Omega .
\]
Among these $k^2$ unit vectors we group the $k$ vectors with $i=j$. Under the identification
$x\otimes\overline y\mapsto xy^\dagger$ of $\C^n\otimes\C^n$ with the $n\times n$ matrices, $v_{ii}$
corresponds to $P_i/\sqrt d$ with $P_i=U_iPU_i^\dagger$, hence
$\langle v_{ii},v_{jj}\rangle=\Tr(P_iP_j)/d$. Let $\sigma=\frac1k\sum_iv_{ii}v_{ii}^\dagger$. Its
nonzero eigenvalues are those of the matrix $(\Tr(P_iP_j)/kd)_{i,j}$, and the expectation of this
matrix in the unit vector $k^{-1/2}(1,\ldots,1)$ is
\[
 f=\frac1{k^2d}\sum_{i,j=1}^k\Tr(P_iP_j)=\frac{\Tr[\Phi(P)^2]}{d}\ \ge\ \frac{(\Tr\Phi(P))^2}{nd}=r,
\]
where the inequality is the Cauchy--Schwarz inequality. We also have $f\le1$ because $0\le\Phi(P)\le\mb I$.
Pinching onto this vector and its orthogonal complement does not decrease the entropy, thus
\[
 S(\sigma)\ \le\ -f\log f-(1-f)\log\frac{1-f}{k-1}=\log k-\Db(f\|1/k)\ \le\ \log k-\Db(r\|1/k),
\]
where the last inequality uses $f\ge r\ge1/k$ and the monotonicity of $a\mapsto\Db(a\|1/k)$ on
$[1/k,1]$. The output state is a mixture of $\sigma$ with weight $1/k$ and of the $k(k-1)$ pure states
$v_{ij}v_{ij}^\dagger$, $i\ne j$, with weight $1/k^2$ each. The entropy of a mixture is at most the
entropy of the weights plus the average entropy of the components, hence
\[
 S\bigl((\Phi_P\otimes\overline{\Phi_P})(\Omega\Omega^\dagger)\bigr)\ \le\
 \frac1k\log k+\Bigl(1-\frac1k\Bigr)\log k^2+\frac1k\,S(\sigma)
 \ \le\ 2\log k-\frac1k\,\Db(r\|1/k),
\]
which is \eqref{eq:two}. Finally, complex conjugation preserves the minimum output entropy.
Therefore \eqref{eq:one-sharp} and \eqref{eq:two} imply
\[
 \Smin(\Phi_P)+\Smin(\overline{\Phi_P})-\Smin(\Phi_P\otimes\overline{\Phi_P})
 \ \ge\ \frac{\Db(r\|1/k)-2L(c)}{k}. \qedhere
\]
\end{proof}

The bounds \eqref{eq:one} and \eqref{eq:one-sharp} do not use the assumption $r\ge1/k$. For the inequality \eqref{eq:k-threshold} of the Letter, note that $(1-r)\log(1-r)\ge-r$ and $1-1/k\le1$ give
\[
 r\,[\log(kr)-1]\ \le\ \Db(r\|1/k)\ \le\ r\log(kr),
\]
where the upper bound uses $r\ge1/k$. Hence the criterion $\Db(r\|1/k)>2L(c)$ requires $k>r^{-1}\exp(2L(c)/r)$, and it holds if $k>r^{-1}\exp(1+2L(c)/r)$.

We close this section with two variants of the channel $\Phi_P$.

\emph{Syndrome measurement.} Suppose $\mb I-P=\sum_{s\ne0}P_s$ with orthogonal projections $P_s$, for instance the projections onto the nontrivial syndromes of a stabilizer code. Perform the measurement with the projections $P$ and $P_s$, $s\ne0$, apply $\Phi$, and replace the output by the maximally mixed state for every outcome $s\ne0$. The resulting channel is
\[
 X\mapsto\Phi(PXP)+\sum_{s\ne0}\Tr(P_sX)\,\frac{\mb I_n}{n}=\Phi_P(X).
\]
Thus the code test may be replaced by a measurement of the checks.

\emph{Output on the label register.} As in~\cite{ChengLovitzWu2026}, one may keep the register which records the error and discard the system. This gives the channel
\[
 \Phi_P^{\mathrm c}(X)=\frac1k\sum_{i,j=1}^k\Tr\bigl(U_iPXPU_j^\dagger\bigr)\,\ket i\bra j+\Tr[(\mb I-P)X]\,\frac{\mb I_k}{k}
\]
with output dimension $k$. For a codeword $\psi$ its output is $G_\psi^{T}/k$, and for the input $\Omega$ the outputs of $\Phi_P\otimes\overline{\Phi_P}$ and of $\Phi_P^{\mathrm c}\otimes\overline{\Phi_P^{\mathrm c}}$ are the two marginals of a pure state. Hence these outputs have the same nonzero eigenvalues as before, and Theorem~\ref{thm:main} holds for $\Phi_P^{\mathrm c}$ with the same proof.

%%%%%%%%%%%%%%%%%%%%%%%%%%%%%%%%%%%%%%%%%%%%%%%%%%%%%%%%%%%%%%%%%%%%%%%%%%%%%%
\subsection{The 50-qubit example: circuits and parameters}
\label{subsec:supp-parameters}

We use the notation of the Letter: $n=2^{50}$, $k=2^{17}$, $m=2^{44}$, the code $P$ in \eqref{eq:code}, the errors $U_i$ in \eqref{eq:errors} with the matrices $Q_{a,i}$ defined by the iteration \eqref{eq:rotation}, and $U_i=D_iU_1$ as in \eqref{eq:Di}.

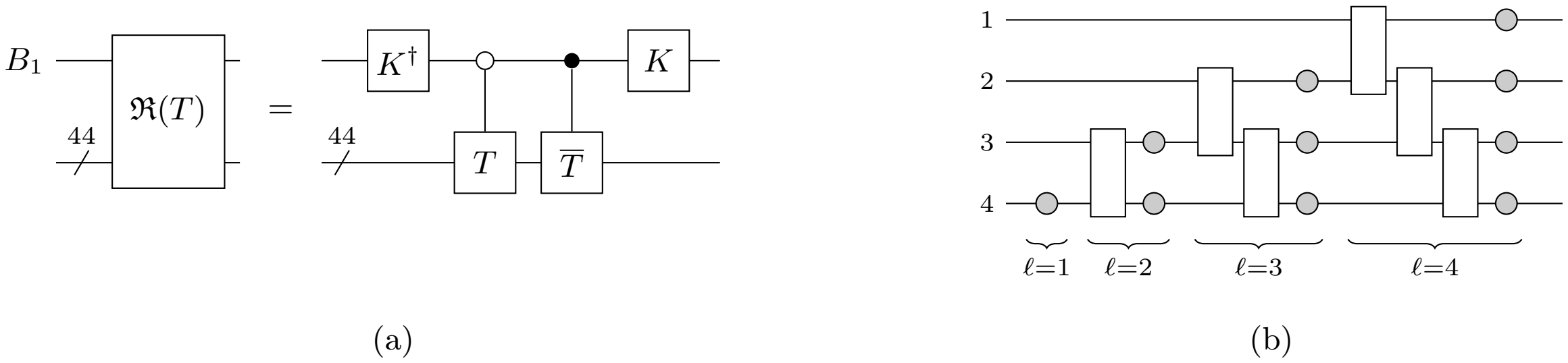
\begin{figure}[htbp]
\centering
\begin{tikzpicture}[x=1cm,y=1cm]
 % ---------------- (a) the real representation
 \node[left,lab] at (0,1.0) {$B_1$};
 \draw (0,1.0)--(1.8,1.0); \draw (0,0)--(1.8,0); \bundle{0.25}{0}{44}
 \node[gate,minimum width=11mm,minimum height=15mm] at (1.1,0.5) {$\rf(T)$};
 \node[lab] at (2.2,0.5) {$=$};
 \draw (2.6,1.0)--(6.5,1.0); \draw (2.6,0)--(6.5,0); \bundle{2.8}{0}{44}
 \node[gate] at (3.35,1.0) {$K^\dagger$};
 \node[circle,draw,fill=white,inner sep=0pt,minimum size=1.7mm] (o) at (4.2,1.0) {}; \node[gate] (T) at (4.2,0) {$T$}; \draw (o)--(T);
 \node[ctrl] (d) at (5.05,1.0) {}; \node[gate] (Tb) at (5.05,0) {$\overline T$}; \draw (d)--(Tb);
 \node[gate] at (5.9,1.0) {$K$};
 \node[lab] at (3.3,-1.75) {(a)};
 % ---------------- (b) the iteration written out for a matrix of size 4
 \begin{scope}[shift={(9.3,1.4)}]
  \foreach \y/\l in {0/1,-0.6/2,-1.2/3,-1.8/4} {\node[left,slab] at (0,\y) {$\l$}; \draw (0,\y)--(5.45,\y);}
  \tikzset{ph/.style={circle,draw,fill=black!20,inner sep=0pt,minimum size=2.1mm}, rot/.style={gate,minimum height=8.6mm,minimum width=3.4mm,inner sep=0pt}}
  \node[ph] at (0.4,-1.8) {};
  \node[rot] at (1.0,-1.5) {}; \node[ph] at (1.45,-1.2) {}; \node[ph] at (1.45,-1.8) {};
  \node[rot] at (2.05,-0.9) {}; \node[rot] at (2.5,-1.5) {};
  \foreach \y in {-0.6,-1.2,-1.8} \node[ph] at (2.95,\y) {};
  \node[rot] at (3.55,-0.3) {}; \node[rot] at (4.0,-0.9) {}; \node[rot] at (4.45,-1.5) {};
  \foreach \y in {0,-0.6,-1.2,-1.8} \node[ph] at (4.9,\y) {};
  \draw[decorate,decoration={brace,mirror,amplitude=2.5pt}] (0.2,-2.15)--(0.6,-2.15) node[midway,below=2pt,slab] {$\ell{=}1$};
  \draw[decorate,decoration={brace,mirror,amplitude=2.5pt}] (0.8,-2.15)--(1.6,-2.15) node[midway,below=2pt,slab] {$\ell{=}2$};
  \draw[decorate,decoration={brace,mirror,amplitude=2.5pt}] (1.85,-2.15)--(3.1,-2.15) node[midway,below=2pt,slab] {$\ell{=}3$};
  \draw[decorate,decoration={brace,mirror,amplitude=2.5pt}] (3.35,-2.15)--(5.05,-2.15) node[midway,below=2pt,slab] {$\ell{=}4$};
 \end{scope}
 \node[lab] at (11.9,-1.75) {(b)};
\end{tikzpicture}
\caption{(a) The real representation \eqref{eq:supp-K}. The matrix $T$ is applied if the qubit $B_1$ is in the state $\ket0$, and $\overline T$ if it is in the state $\ket1$. (b) The iteration \eqref{eq:rotation} written out for a matrix of size four. The horizontal lines are the coordinates, the boxes are plane rotations and the circles are phases. Each of them has its own parameters.}
\label{fig:details}
\end{figure}

\emph{Circuits.} The map $\rf$ in \eqref{eq:rf} is real linear and multiplicative, and it sends adjoints to transposes. In particular, $\rf(Q)$ is real orthogonal if $Q$ is unitary. It is implemented by controlled gates. Let
$K=\frac1{\sqrt2}\bigl(\begin{smallmatrix}1&1\\-\mathrm i&\mathrm i\end{smallmatrix}\bigr)$ act on the
qubit $B_1$. Then via direct computation, we have
\begin{equation}
 \rf(T)=(K\otimes\mb I)\bigl(\ket0\bra0\otimes T+\ket1\bra1\otimes\overline T\bigr)(K^\dagger\otimes\mb I),
 \label{eq:supp-K}
\end{equation}
see Fig.~\ref{fig:details}(a). Each matrix $Q_{a,i}$ consists of $m(m-1)/2$ rotations of two adjacent coordinates and
$m(m+1)/2$ phases, see Fig.~\ref{fig:details}(b), which makes $2^{22}\,m(m-1)/2$ plane rotations in total. The channel $\Phi_P$ is implemented by the circuit in Fig.~\ref{fig:fifty}(b). Indeed, by \eqref{eq:decode} and \eqref{eq:Di} and since $U_1^2=\mb I$, the code test followed by the error $U_i$ is equal to the gates $U_1$, the test whether all control qubits are in the state $\ket+$, and the matrix $D_i$. By the remark on syndrome measurements above, this test may be performed by measuring each control qubit in the basis $\ket\pm$. If the test rejects, the 50 qubits are replaced by the maximally mixed state, for instance by a uniformly random Pauli operator on every qubit. In total the circuit acts on $50+17=67$ qubits.

\emph{Lists of values.} Each parameter has a finite list of values with positive weights. Let $M=65m+1$. A phase
$\zeta_j$ takes the values $e^{2\pi\mathrm i v/M}$, $v=0,\ldots,M-1$, each with weight $1/M$. A sign
takes the values $-1,+1$ with weight $1/2$. A parameter $z_j$ at level $\ell$ takes the values
$\xi_v=(1+\cos\alpha_v)/2$ with $\alpha_v=(v+\frac12)\pi/M$, $v=0,\ldots,M-1$, and $\xi_v$ has the
weight
\begin{equation}
 (\ell-j)\,(1-\xi_v)^{\ell-j-1}\,w_v,\qquad
 w_v=\frac1M\Bigl(1-2\sum_{q=1}^{(M-1)/2}\frac{\cos(2q\alpha_v)}{4q^2-1}\Bigr).
 \label{eq:supp-alphabet}
\end{equation}
The numbers $w_v$ are the weights of Fej\'er's quadrature rule~\cite{Fejer1933} on $[0,1]$. We show in
Lemma~\ref{lem:lists} that the weights of each parameter are positive and sum to one. All values in
the lists are algebraic numbers, since $\sqrt{\xi_v}=\cos(\alpha_v/2)$ and
$\sqrt{1-\xi_v}=\sin(\alpha_v/2)$. In the following, the mean over a set of parameters refers to the
product of these weights.

\emph{The polynomial $H$.} Recall $A_{ij}=\frac1{32}\sum_aQ_{a,i}^\dagger Q_{a,j}$ and $T_W=\sum_{i\ne j}W_{ij}A_{ij}$, which is a Hermitian $m\times m$ matrix for every Hermitian $W$ with zero diagonal. In \eqref{eq:H}, $x$ is uniformly distributed on the unit sphere of
$\C^m$, and $W$ is independent of $x$ and uniformly distributed on the unit sphere, with respect
to the Hilbert--Schmidt norm, of the real vector space of Hermitian $k\times k$ matrices with zero
diagonal. Note that $H$ is a
nonnegative polynomial of degree at most $64m$ in the entries of the matrices $Q_{a,i}$ and their
complex conjugates, with explicit coefficients. Indeed, for a uniformly distributed unit vector
$y\in\R^N$ the mean of a monomial in the coordinates of $y$ vanishes if some exponent is odd, and
\[
 \E\prod_{j}y_j^{2\beta_j}=
 \frac{\prod_j(2\beta_j-1)!!}{N(N+2)\cdots(N+2|\beta|-2)},\qquad|\beta|=\sum_j\beta_j ,
\]
where $(-1)!!=1$. We apply this formula with $N=2m$ to the real and imaginary parts of $x$, and with
$N=k(k-1)$ to the coordinates of $W$ in the orthonormal basis $(E_{ij}+E_{ji})/\sqrt2$,
$\mathrm i(E_{ij}-E_{ji})/\sqrt2$, $i<j$.

\emph{The rule.} Order the pairs $(a,i)$ lexicographically. Within each matrix $Q_{a,i}$
take the levels $\ell=m,m-1,\ldots,1$, and within each level take first $z_1,\ldots,z_{\ell-1}$, then
the signs $\epsilon_1,\delta_1,\ldots,\epsilon_{\ell-1},\delta_{\ell-1}$, then the phases
$\zeta_1,\ldots,\zeta_\ell$. Fix the parameters one after another in this order. When a parameter is
to be fixed, consider for each value in its list the mean of $H$ over all later parameters, with the
earlier parameters at their fixed values and the present parameter at this value. Give the parameter
the first value in its list for which this mean is not larger than the weighted average of these means
over the list. Such a value exists, because a weighted average is not smaller than all of its terms.
After the last step all parameters are fixed. This determines the unitaries $Q_{a,i}$ by
\eqref{eq:rotation} and hence the errors $U_i$ by \eqref{eq:errors}.

%%%%%%%%%%%%%%%%%%%%%%%%%%%%%%%%%%%%%%%%%%%%%%%%%%%%%%%%%%%%%%%%%%%%%%%%%%%%%%
\subsection{Proof of Theorem~\ref{thm:50}}
\label{subsec:supp-fifty}

We prove four lemmas. The first one reduces the Knill--Laflamme defect to the matrices $T_W$, the next
two show that the mean of $H$ over all parameters is less than one, and the last one shows that
$H(Q)<1$ bounds the defect.

\begin{lemma}[The code averages the relative errors]\label{lem:average}
The identity \eqref{eq:compression} holds for all $i,j$. Moreover,
\[
 C_{\bU}(P)=\sup_W\|T_W\|,
\]
where the supremum is over all Hermitian $k\times k$ matrices $W$ with zero diagonal and
$\|W\|_2=1$.
\end{lemma}

\begin{proof}
By \eqref{eq:Di} and $U_1^2=\mb I$,
\[
 U_iJ\xi=D_i\bigl(\ket+^{\otimes5}\otimes\xi\bigr)
 =\frac1{\sqrt{32}}\sum_a\ket a\otimes\rf\bigl(Q_{a,1}^\dagger Q_{a,i}\bigr)\xi ,
\]
and using the properties of $\rf$,
\[
 J^\dagger U_i^\dagger U_jJ
 =\frac1{32}\sum_a\rf\bigl(Q_{a,1}^\dagger Q_{a,i}\bigr)^{T}\rf\bigl(Q_{a,1}^\dagger Q_{a,j}\bigr)
 =\frac1{32}\sum_a\rf\bigl(Q_{a,i}^\dagger Q_{a,j}\bigr)=\rf(A_{ij}).
\]
For the second claim, note that $P=JJ^\dagger$. By Proposition~\ref{prop:supp-defect} and \eqref{eq:compression}, $C_{\bU}(P)$ is the supremum of the norms of the operators
\[
 J^\dagger\Bigl(\sum_{i\ne j}W_{ij}U_i^\dagger U_j\Bigr)J=\sum_{i\ne j}W_{ij}\,\rf(A_{ij}).
\]
By \eqref{eq:supp-K}, $\rf(T)$ is unitarily equivalent to $T\oplus\overline T$ for every $T$, with the same unitary $K\otimes\mb I$. Hence the operator above is unitarily equivalent to
\[
 \sum_{i\ne j}W_{ij}\bigl(A_{ij}\oplus\overline{A_{ij}}\bigr)=T_W\oplus\overline{T_{\overline W}},
\]
whose norm is $\max\{\|T_W\|,\|T_{\overline W}\|\}$. Since $W\mapsto\overline W$ preserves the unit sphere, the claim follows.
\end{proof}

\begin{lemma}[The lists reproduce the Haar measure]\label{lem:lists}
The weights of each parameter are positive and sum to one, and the mean of $H$ over all parameters
is equal to $\E H(Q)$ for independent Haar distributed unitaries $Q_{a,i}$.
\end{lemma}

\begin{proof}
Consider first continuous parameters. Let the phases be independent and uniform on the unit circle,
the signs independent and uniform, and let the $z_j$ at level $\ell$ be independent with density
$(\ell-j)(1-z)^{\ell-j-1}$ on $[0,1]$. By \eqref{eq:rotation}, the entries of the first column of
$Q^{(\ell)}$ have the squared moduli
\[
 z_1,\quad(1-z_1)z_2,\quad\ldots,\quad(1-z_1)\cdots(1-z_{\ell-2})z_{\ell-1},
 \quad(1-z_1)\cdots(1-z_{\ell-1}).
\]
Splitting off successively a fraction of the remaining mass with density $(\ell-j)(1-z)^{\ell-j-1}$
gives the uniform distribution on the simplex. Together with the independent uniform phases, the
first column is uniformly distributed on the unit sphere of $\C^\ell$. By induction, the last factor in
\eqref{eq:rotation} is an independent Haar unitary on the orthogonal complement of the first basis
vector. A unitary with a uniformly distributed first column, multiplied from the right by an
independent Haar unitary of this complement, is Haar distributed, see~\cite[Chapter~1]{Meckes2019}. Hence the continuous
parameters give independent Haar unitaries $Q_{a,i}$.

It remains to show that the lists give the same mean of $H$ as the continuous parameters. With the
substitution $z=(1+\cos\alpha)/2$, the polynomials of degree less than $M$ in $z$ are spanned by
$\cos(q\alpha)$, $0\le q<M$, and
\[
 \int_0^1\cos(q\alpha)\,dz=\frac12\int_0^\pi\cos(q\alpha)\sin\alpha\,d\alpha=
 \begin{cases}1,&q=0,\\0,&q\ \text{odd},\\-1/(q^2-1),&q\ge2\ \text{even}.\end{cases}
\]
On the other hand, summing geometric progressions shows that for $0\le q,q'<M$
\[
 \sum_{v=0}^{M-1}\cos(q\alpha_v)\cos(q'\alpha_v)=
 \begin{cases}M,&q=q'=0,\\M/2,&q=q'\ge1,\\0,&q\ne q'.\end{cases}
\]
Comparing the two formulas with \eqref{eq:supp-alphabet}, we obtain
$\sum_vw_v\,\phi(\xi_v)=\int_0^1\phi(z)\,dz$ for every polynomial $\phi$ of degree less than $M$.
The weights $w_v$ are positive because $2\sum_{q=1}^{N}(4q^2-1)^{-1}=1-(2N+1)^{-1}<1$ for every $N$.

Now fix a rotation $G_j$ at some level $\ell$ of one of the matrices $Q_{a,i}$, and fix all other
parameters. Each entry of the product \eqref{eq:rotation} contains at most one entry of $G_j$, and $H$
has degree at most $64m$, hence each monomial of $H$ has degree at most $64m$ in $c_j$ and $s_j$
together. The average over the two signs removes the odd powers of $c_j$ and of $s_j$, and what
remains is a polynomial of degree at most $32m$ in $z_j$. Multiplied with the density
$(\ell-j)(1-z_j)^{\ell-j-1}$ its degree is less than $33m<M$, so the weights \eqref{eq:supp-alphabet} give
the same mean as the density. Applied to the constant polynomial, this also shows that the weights
\eqref{eq:supp-alphabet} sum to one. In the same way, each entry of \eqref{eq:rotation} contains a given
phase at most once. Thus $H$ is a trigonometric polynomial of degree at most $64m<M$ in this phase,
and its average over the $M$-th roots of unity equals its average over the unit circle. Applying these
identities to one parameter after another proves the lemma.
\end{proof}

\begin{lemma}[The Haar mean of $H$]\label{lem:haar-mean}
For independent Haar distributed unitaries $Q_{a,i}$ we have $\E H(Q)<2\times10^{-12}$.
\end{lemma}

\begin{proof}
We bound the means of the two terms in \eqref{eq:H} separately. For the second term, let $i\ne j$. The unitaries $Q_{a,i}^\dagger Q_{a,j}$, $a\in\{0,1\}^5$, are independent and Haar
distributed, and the trace of a Haar unitary has mean zero and second absolute moment one. Hence
$\E|\Tr A_{ij}|^2=1/32$, and the mean of the second term is
\[
 \frac{10^6}{m^2}\cdot\frac{k(k-1)}{32}<\frac{10^6}{2^{59}}<1.8\times10^{-12}.
\]
For the first term, fix $x$ and $W$, denote $Z=x^\dagger T_Wx$, and set $t=2/9$, so that
$\theta=32t(m-1)$. By the definition of $A_{ij}$,
\[
 Z=\frac1{32}\sum_a\sum_{i\ne j}W_{ij}\,\langle Q_{a,i}x,Q_{a,j}x\rangle ,
\]
and the vectors $Q_{a,i}x$ are independent and uniformly distributed on the unit sphere of $\C^m$.
We compare them with Gaussian vectors. Let $\rho_{a,i}$ be independent random variables, independent of
the $Q_{a,i}$, with the distribution of the norm of a centered complex Gaussian vector in $\C^m$ with
covariance $\mb I_m/m$. Then $\gamma_{a,i}=\rho_{a,i}Q_{a,i}x$ are independent Gaussian vectors with this
covariance. Let $Z'$ be defined as $Z$ with $Q_{a,i}x$ replaced by $\gamma_{a,i}$. Since $W$ has zero
diagonal, the mean of $Z'$ conditioned on the $Q_{a,i}$ is $\mu Z$, where $\mu=(\E\rho_{a,i})^2$.
We have $\E\rho_{a,i}^2=1$ and
$\operatorname{Var}(\rho_{a,i})\le\E(\rho_{a,i}-1)^2\le\E(\rho_{a,i}^2-1)^2=1/m$, hence
$\mu\ge1-1/m$. By Jensen's inequality,
\[
 \E\,e^{\pm\theta Z}\ \le\ \E\,e^{\pm\theta Z'/\mu}.
\]
The right-hand side can be computed. Indeed, $32mZ'$ is a sum of $32m$ independent copies of
$\gamma^\dagger W\gamma$, where $\gamma$ is a standard complex Gaussian vector in $\C^k$, one copy for
each $a$ and each of the $m$ coordinates. Diagonalizing $W$ gives
$\E\exp(\tau\gamma^\dagger W\gamma)=\det(\mb I_k-\tau W)^{-1}$ for real $|\tau|<1$. With
$t'=\theta/(32m\mu)\le t$ we obtain
\[
 \E\,e^{\pm\theta Z}\ \le\ \det(\mb I_k\mp t'W)^{-32m}
 =\exp\Bigl(32m\sum_{q\ge2}\frac{(\pm t')^q\Tr W^q}{q}\Bigr)
 \ \le\ \exp\bigl(32m\,[-\log(1-t)-t]\bigr),
\]
where we used $\Tr W=0$ and $|\Tr W^q|\le(\Tr W^2)^{q/2}=1$ for $q\ge2$. Since
$p(u)\le\cosh(\theta u)$, the same bound holds for $\E\,p(Z)$, for every $x$ and $W$.

Next we bound $p(0.287)$ from below. Let $\nu=0.287\,\theta$, so that $\nu<2.05\,m$. The terms of
degree larger than $32m$ in the series of $e^\nu$ sum to at most
$(e\nu/32m)^{32m}<1/4\le e^{\nu}/4$, while $\cosh\nu\ge e^\nu/2$. Hence $p(0.287)\ge e^{\nu}/4$.
Combining the two bounds, the mean of the first term in \eqref{eq:H} is at most
\[
 4000\cdot3^{m-1}\cdot1001^{k^2}\exp\bigl(32m\,[-\log(1-t)-t]-\nu\bigr)
 =4000\exp\bigl(-\eta m+k^2\log1001+0.287\cdot32t-\log3\bigr),
\]
where
\[
 \eta=32\bigl[0.287\,t+\log(1-t)+t\bigr]-\log3>0.011 .
\]
Since $k^2=m/1024$ and $\log1001<7$, the exponent is less than $-(0.011-7/1024)\,m+1<-0.004\,m+1$.
With $m=2^{44}$ the mean of the first term is less than $10^{-13}$, and the lemma follows.
\end{proof}

\begin{lemma}[From $H$ to the defect]\label{lem:below-one}
Suppose the unitaries $Q_{a,i}$ satisfy $H(Q)<1$. Then $C_{\bU}(P)\le0.433$.
\end{lemma}

\begin{proof}
By Lemma~\ref{lem:average}, $C=C_{\bU}(P)$ is the supremum of $\|T_W\|$ over the unit sphere, and it is
attained at some $W_0$. Suppose $C>0.433$. We show that then the first term of \eqref{eq:H} is at
least one.

Since the second term of \eqref{eq:H} is less than one, the Cauchy--Schwarz inequality gives for
every $W$ on the unit sphere
\[
 |\Tr T_W|\ \le\ \Bigl(\sum_{i\ne j}|\Tr A_{ij}|^2\Bigr)^{1/2}<\frac{m}{1000}.
\]
The map $W\mapsto T_W$ is linear and $\|T_W\|\le C\,\|W\|_2$. Hence $\|T_W\|\ge0.998\,C$ for all $W$
on the unit sphere with $\|W-W_0\|_2\le1/500$. These $W$ form a cap of the sphere, and the
probability of this cap is at least $1001^{-k^2}$. Indeed, take a maximal set of points on the sphere
with mutual distances larger than $1/500$. The caps of radius $1/500$ around these points cover the
sphere and have equal probability. The balls of radius $1/1000$ around the points are disjoint and
contained in a ball of radius $1001/1000$ of the real vector space of dimension $k(k-1)$, hence there
are at most $1001^{k(k-1)}$ points.

Fix $W$ in the cap. Let $A=T_W$ or $A=-T_W$, with the sign chosen such that $\lambda=\|T_W\|$ is the
largest eigenvalue of $A$, and let $e$ be a corresponding unit eigenvector. We decompose the uniformly
distributed unit vector $x$ as
\[
 x=\sqrt{\kappa}\;\omega\,e+\sqrt{1-\kappa}\;y,
\]
where $|\omega|=1$ and $y$ is a unit vector orthogonal to $e$. Then
$\Pr(\kappa\ge\tau)=(1-\tau)^{m-1}$ for $0\le\tau\le1$, the vector $y$ is uniformly distributed on
the unit sphere of the orthogonal complement of $e$, and $\kappa$ and $y$ are independent. Since
$Ae=\lambda e$,
\[
 x^\dagger Ax=\kappa\lambda+(1-\kappa)\,y^\dagger Ay .
\]
The mean of $y^\dagger Ay$ is
\[
 \E\,y^\dagger Ay=\frac{\Tr A-\lambda}{m-1}\ \ge\ -\frac{m/1000+C}{m-1}>-0.003\,C .
\]
Together with $y^\dagger Ay\le C$ this implies that $y^\dagger Ay>-0.005\,C$ holds with probability at
least $0.002/1.005>1/1000$. If in addition $\kappa\ge2/3$, which has probability $3^{-(m-1)}$, then
\[
 |x^\dagger T_Wx|\ \ge\ x^\dagger Ax\ \ge\ \Bigl(\frac23\cdot0.998-\frac13\cdot0.005\Bigr)C
 >0.6636\cdot0.433>0.287 .
\]
The polynomial $p$ is positive, even, and increasing on $[0,\infty)$. Therefore
\[
 \E_{x,W}\,p\bigl(x^\dagger T_Wx\bigr)\ \ge\ \frac{p(0.287)}{1000\cdot3^{m-1}\cdot1001^{k^2}},
\]
that is, the first term of \eqref{eq:H} is at least one. This contradicts $H(Q)<1$.
\end{proof}

\begin{proof}[Proof of Theorem~\ref{thm:50}]
By Lemma~\ref{lem:lists} and Lemma~\ref{lem:haar-mean}, the mean of $H$ over all parameters is less
than one. The rule stated above never increases the conditional mean, hence the
unitaries $Q_{a,i}$ fixed by the rule satisfy $H(Q)<1$, and Lemma~\ref{lem:below-one} gives
$C_{\bU}(P)\le0.433$.

The errors $U_i$ and the projection $P$ are real, therefore $\overline{\Phi_P}=\Phi_P$. We apply
Theorem~\ref{thm:main} with $c=0.433$, $r=1/32$ and $k=2^{17}$, and obtain
\[
 \Smin(\Phi_P)\ \ge\ 17\log2-\frac{L(0.433)}{2^{17}},\qquad
 \Smin(\Phi_P\otimes\Phi_P)\ \le\ 34\log2-\frac{\Db(1/32\,\|\,2^{-17})}{2^{17}} .
\]
Numerically, $L(0.433)=0.11128\ldots$ and $\Db(1/32\,\|\,2^{-17})=0.22918\ldots$, which gives the gap
$5.04\times10^{-8}$. The stated bound also follows from elementary inequalities. We have
$\Db(r\|1/k)\ge r[\log(kr)-1]$, and
\[
 L(c)=\sum_{j\ge2}\frac{c^j}{j(j-1)}\ \le\ \frac{c^2}{2}+\frac{c^3}{6}+\frac{c^4}{12}
       +\frac{c^5}{20(1-c)},
\]
which gives $L(0.433)<0.11155$. With $\log2>0.69314$ we conclude
\[
 \frac{\Db(1/32\,\|\,2^{-17})-2L(0.433)}{2^{17}}\ \ge\
 \frac{(12\log2-1)/32-0.2231}{2^{17}}>4\times10^{-8}. \qedhere
\]
\end{proof}

We add three remarks. First, since $H(Q)\ge1$ whenever $C_{\bU}(P)>0.433$, Markov's inequality and Lemma~\ref{lem:haar-mean} show that independent Haar distributed unitaries $Q_{a,i}$ satisfy $C_{\bU}(P)\le0.433$ with probability larger than $1-2\times10^{-12}$. Second, the sharper bound \eqref{eq:one-sharp} is essential here. With $c=0.433$ the purity bound
\eqref{eq:one} only gives $k\log(1+c^2/k)=0.1874\ldots$ in place of $L(c)=0.1112\ldots$, and twice
this number is larger than $\Db(1/32\,\|\,2^{-17})$, see Fig.~\ref{fig:plot}. Third, the parameters are chosen as follows. With $c=0.433$ and $r=1/32$, the inequality \eqref{eq:k-threshold} reads $k>32\exp(1+64L(c))\approx1.08\times10^5$, and we take
the next power of two. The proof of $C_{\bU}(P)\le0.433$ works with $m=1024k^2=2^{44}$.
Together with the five control qubits and the doubling of the dimension in $\rf$ we arrive at
$5+1+44=50$ qubits. In terms of error correction, the code exceeds the Hamming bound by the factor $2^{12}$, and still on
every codeword the square-root measurement identifies which of the $2^{17}$ errors occurred, up to an
error probability of at most $0.433^2/2^{17}<1.5\times10^{-6}$ by Proposition~\ref{prop:supp-defect}.

%%%%%%%%%%%%%%%%%%%%%%%%%%%%%%%%%%%%%%%%%%%%%%%%%%%%%%%%%%%%%%%%%%%%%%%%%%%%%%
\subsection{From the minimum output entropy to the classical capacity}
\label{subsec:supp-capacity}

We recall the construction of Shor~\cite{Shor2004,Shor2004Erratum}, which turns nonadditivity of the minimum output entropy into superadditivity of the Holevo information
\[
 \chi_{\max}(\Lambda)=\max_{\{p_x,\rho_x\}}\Bigl[S\Bigl(\sum_xp_x\Lambda(\rho_x)\Bigr)-\sum_xp_xS\bigl(\Lambda(\rho_x)\bigr)\Bigr].
\]

\begin{lemma}\label{lem:supp-extension}
Let $\Psi$ be a channel with input dimension $d'$ and output dimension $N$, and let $W_z$, $z\in\mc Z$, be finitely many unitaries on $\C^N$ such that $|\mc Z|^{-1}\sum_zW_zYW_z^\dagger=\Tr(Y)\,\mb I_N/N$ for all $Y$. Define the channel $\widehat\Psi$ with input space $\C^{|\mc Z|}\otimes\C^{d'}$ by
\begin{equation}\label{eq:supp-extension}
 \widehat\Psi(\rho)=\sum_{z\in\mc Z}W_z\,\Psi\bigl(\bra z\rho\ket z\bigr)\,W_z^\dagger ,
\end{equation}
where $\bra z\rho\ket z=(\bra z\otimes\mb I)\rho(\ket z\otimes\mb I)$. Then $\chi_{\max}(\widehat\Psi)=\log N-\Smin(\Psi)$.
\end{lemma}

\begin{proof}
Write $\bra z\rho\ket z=q_z\rho_z$ with a probability distribution $q_z$ and states $\rho_z$. Then $\widehat\Psi(\rho)$ is a mixture of the states $W_z\Psi(\rho_z)W_z^\dagger$, and concavity of the entropy gives $S(\widehat\Psi(\rho))\ge\Smin(\Psi)$. Since the entropy of a state on $\C^N$ is at most $\log N$, we obtain $\chi_{\max}(\widehat\Psi)\le\log N-\Smin(\Psi)$. Conversely, let $\rho_*$ be a state with $S(\Psi(\rho_*))=\Smin(\Psi)$, and consider the states $\ket z\bra z\otimes\rho_*$, $z\in\mc Z$, with equal probabilities. Their outputs $W_z\Psi(\rho_*)W_z^\dagger$ have entropy $\Smin(\Psi)$, and the average output is $\mb I_N/N$. Hence $\chi_{\max}(\widehat\Psi)\ge\log N-\Smin(\Psi)$.
\end{proof}

\begin{corollary}\label{cor:supp-capacity}
Let $\Phi_P$ be the channel of Theorem~\ref{thm:50}, and let $\widehat{\Phi_P}$ be defined by \eqref{eq:supp-extension} with the Pauli operators $W_{u,v}=\bigotimes_{j=1}^{50}X^{u_j}Z^{v_j}$, $u,v\in\{0,1\}^{50}$. Then $\widehat{\Phi_P}$ has 150 input qubits and 50 output qubits, and
\[
 \mc C(\widehat{\Phi_P})\ \ge\ \frac12\,\chi_{\max}\bigl(\widehat{\Phi_P}\otimes\widehat{\Phi_P}\bigr)\ >\ \chi_{\max}(\widehat{\Phi_P})+2\times10^{-8}.
\]
\end{corollary}

\begin{proof}
The Pauli operators satisfy the assumption of Lemma~\ref{lem:supp-extension} with $N=n=2^{50}$, and so do the operators $W_z\otimes W_{z'}$ on $\C^n\otimes\C^n$. After reordering the tensor factors, $\widehat{\Phi_P}\otimes\widehat{\Phi_P}$ is the channel \eqref{eq:supp-extension} for $\Phi_P\otimes\Phi_P$ and these operators. Hence Lemma~\ref{lem:supp-extension} gives
\[
 \chi_{\max}(\widehat{\Phi_P})=\log n-\Smin(\Phi_P),\qquad
 \chi_{\max}\bigl(\widehat{\Phi_P}\otimes\widehat{\Phi_P}\bigr)=2\log n-\Smin(\Phi_P\otimes\Phi_P),
\]
and by Theorem~\ref{thm:50}
\[
 \frac12\,\chi_{\max}\bigl(\widehat{\Phi_P}\otimes\widehat{\Phi_P}\bigr)-\chi_{\max}(\widehat{\Phi_P})
 =\frac12\bigl[2\,\Smin(\Phi_P)-\Smin(\Phi_P\otimes\Phi_P)\bigr]>2\times10^{-8}.
\]
The first inequality of the corollary holds because the classical capacity is at least $\chi_{\max}(\Lambda^{\otimes2})/2$ for every channel $\Lambda$~\cite{Holevo1998,SchumacherWestmoreland1997}.
\end{proof}

The same argument applies to the channel $\Phi_P^{\mathrm c}$ defined after the proof of Theorem~\ref{thm:main}, whose output is the label register of 17 qubits. Its extension by the Pauli operators on 17 qubits has $34+50=84$ input qubits and 17 output qubits.

\end{document}